\documentclass[11pt, a4paper, twocolumn, headerbox]{everythingbagel}

\ifdefined\pdfinfoomitdate \pdfinfoomitdate=1 \fi
\ifdefined\pdftrailerid \pdftrailerid{redacted} \fi

\usepackage{booktabs}
\usepackage{tabularx}
\usepackage{xltabular} 
\usepackage{float} 
\usepackage{everythingbagel-colors}
\usepackage[dvipsnames]{xcolor}

\usepackage[normalem]{ulem}
\newif\iftrackchanges
\trackchangestrue
\DeclareRobustCommand{\add}[1]{\leavevmode\iftrackchanges{\color{red}#1}\else#1\fi}

\makeatletter
\DeclareRobustCommand{\twocolbreak}{%
  \if@twocolumn\expandafter\@firstoftwo\else\expandafter\@secondoftwo\fi
  {\\}{\unskip\space\ignorespaces}}
\makeatother
\DeclareRobustCommand{\figicon}[1]{\raisebox{-0.18ex}{\includegraphics[height=1.8ex]{fig/icons/#1}}}

\title{AI Alignment and Governance \twocolbreak as Normative Institutional Design}

\keywords{AI Alignment, AI Governance, Moral Philosophy, Political Theory, Legal Theory, Value Pluralism, Institutional Design}

\usepackage[authoryear, sort&compress, round]{natbib}

\graphicspath{{figures/}}

\headerlogo{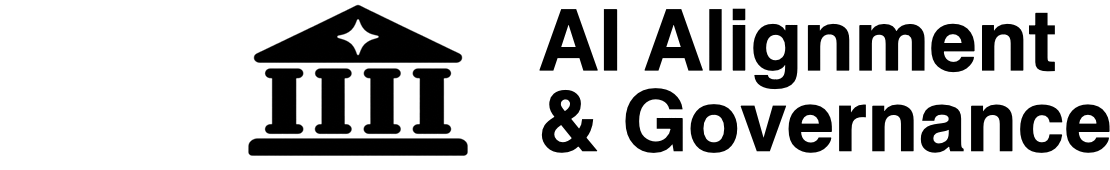}
\headerlogowidth{36mm}
\headerlogoposition{bottomright}

\renewcommand{\today}{}

\correspondingauthor{maty@stanford.edu}

\codeanddataurl{https://www.aialigngov.org}

\author[1]{Maty Bohacek}
\author[1]{Rob Reich}
\author[2]{Roma Patel}

\affil[1]{Stanford University}
\affil[2]{Google DeepMind}

\begin{document}

\begin{abstract}
Technical approaches to AI alignment and governance have increasingly drawn on traditions developed for problems in moral philosophy, political theory, and legal systems---from constitutionalism and social choice, to deliberative democracy and virtue ethics. However, technical alignment methods draw on these traditions unevenly. Some traditions, such as constitutionalism, have inspired substantial bodies of technical work, while others remain largely unexplored. Moreover, alignment methods often carry over only a fraction of the concepts that make up the traditions they draw on. In order to provide a systematic understanding of this landscape, we construct a property space that places AI alignment and governance approaches into fifteen regimes, records who holds authority over their norms, and maps each approach to the traditions in philosophy, political theory, and legal theory that it draws on.              
We use this property space to study existing alignment techniques and identify three main findings. First, mapping the landscape of prominent alignment techniques reveals comparatively underexplored regimes, which suggest new directions for AI alignment and governance. Second, we highlight a recurring tendency of alignment methods to treat normative disagreement as a problem to be \textit{resolved away}, even when drawing from underlying traditions that argue against such reduction.
Third, we show how \textit{normative translation} can omit key concepts when technical methods carry over only some of the concepts of the traditions they draw on, with consequences for how the resulting systems handle disagreement and who holds authority over their norms.
Together, these findings point toward a broader goal for AI alignment and governance: not invisibly collapsing normative disagreement, but building systems and institutions that can hold, govern, contest, and revisit competing normative commitments.


\end{abstract}

\maketitle

\section{Introduction}
\label{sec:introduction}

\begin{figure*}[t]
    \centering
    \includegraphics[width=\textwidth]{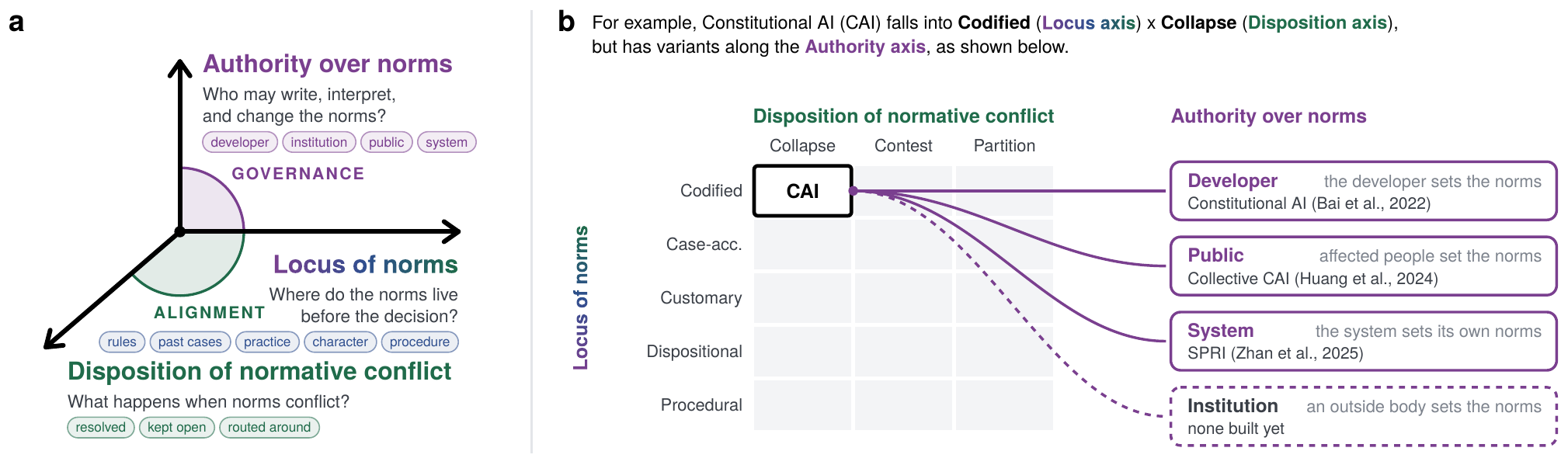}
    \caption{\textbf{Overview of the Normative Design Space.} (a) Three main axes highlight who has \textit{authority over norms} (governance), where the \textit{locus of norms} is specified (shared by governance and alignment methods), and what the \textit{disposition of normative conflict} is (alignment methods). (b) An illustration of one alignment method. Constitutional AI falls into Codified and Collapse, while its variants take their norms from the developer~\citep{bai2022constitutional}, public inputs~\citep{huang2024collective}, or the AI system itself~\citep{zhan2025spri}. 
    }
    \label{fig:overview}
\end{figure*}

What should an AI system do when the values it is meant to follow conflict? How should human preferences that differ across individuals determine its behavior? Should those preferences be aggregated into an objective, encoded as explicit principles, or resolved through deliberation? And when reasonable people continue to disagree, should an aligned system resolve it at all, or instead preserve and govern disagreement over time?
These questions are increasingly central to AI alignment and governance, but they are not uniquely questions about AI. 
Subfields of philosophy have long studied how competing values and obligations should be weighed~\citep{ross1930right,berlin1969four}; 
political theory has asked how institutions can govern populations that disagree in a legitimate and stable fashion~\citep{rawls1993political, habermas1996between}; and legal jurisprudence has developed systems to specify and contest norms over time, as societies evolve~\citep{hart1961concept, dworkin1988law}. 
These traditions have been realized as parts of concrete institutional structures---from codified rules in constitutions to democratic procedures aggregating competing preferences---and have resulted in different institutional arrangements for operating and governing under disagreement. 

In recent years, the fields of AI alignment and governance have begun to draw on these traditions. For example, Constitutional AI~\citep{bai2022constitutional} encodes normative principles for AI systems to follow in an explicit, easily understandable natural-language artifact (often called ``a constitution,'' ``model spec,'' or ``code of conduct''); social-choice approaches to human preference learning aggregate judgments according to formal axioms~\citep{ge2024axioms}; deliberative approaches derive principles through collective procedures~\citep{huang2024collective}; and pluralistic systems attempt to represent heterogeneous and sometimes directly opposing values~\citep{feng-etal-2024-modular, sorensen-etal-2025-value}. As a result of the success of these technical approaches, concepts originating in moral philosophy, jurisprudence, and political theory have become a regular part of the technical vocabulary of AI alignment and governance.

Yet, this transfer of concepts is often selective. For example, Constitutional AI~\citep{bai2022constitutional} draws on the legal concept of constitutionalism but carries over only some of its components, namely the codification of rules, and not the frameworks to contest and revise them, as we illustrate in Section~\ref{sec:case_studies}. 
Some simplifications follow from engineering or infrastructural constraints; but others are design choices made by AI developers that shape the resulting system. Our broader concern with such translations is that the \textbf{normative behavior of a system can change when a concept is separated from the institutional context in which it performed its function}. 
We call the process by which a method carries over the concepts of a tradition \textit{normative translation}, and in this paper, ask what consequences follow when concepts are only partially preserved in translation, a case we refer to as \textit{normative mistranslation}.

To study this, we systematically map AI alignment and governance approaches to the traditions in political theory, legal theory, and philosophy that they draw on, by asking which regime each approach falls in. 
Following the typology construction of \citet{collier2012putting}, we organize approaches according to three dimensions that have broad implications for AI alignment and governance: where norms reside, what happens when norms conflict, and who holds authority over them (Figure~\ref{fig:overview}). 
We survey AI alignment and governance approaches and provide a searchable encyclopedia of these traditions, their concepts, and the approaches that draw on them.
We then map these approaches to the constructed property space, finding systemic gaps in the \textit{coverage} of existing implementations.
Finally, we study how technical implementations translate concepts from normative traditions, finding that the omission of key institutional mechanisms can shape the representation of values, resolution of disagreement, and authoritative power over normative decisions.
Our goal is not to critique AI systems for not reproducing a tradition identically, but to argue that drawing on a tradition should make its institutional assumptions explicit, and that some gaps are worth filling, such as appeal for written specifications (Section~\ref{subsec:worked-example}). By organizing the space of concepts holistically, we hope to provide a systematic basis for exploring alternatives for future systems, identifying the origins, strengths, and limitations of existing approaches, and understanding the consequences of normative translation in AI alignment.

\section{Related Work}
\label{sec:relwork}

\paragraph{Normative theory in AI alignment.}
A growing body of work draws on normative concepts from philosophy, political theory, and jurisprudence~\citep{gabriel2020artificial, dobbe2021hard, zhi2025beyond, laukkonen2026positive}. Some examples include pluralistic alignment~\citep{sorensen-etal-2025-value}, social choice for aggregating heterogeneous human preferences~\citep{conitzer2024social, maurarivero2025utilityinspiredrewardtransformationsimprove}, deliberative and collective alignment~\citep{ovadya2024democratic, tessler2024ai}, adversarial red-teaming for safety~\citep{perez2022red, patel2025training}, constitutionalism for principle-based alignment~\citep{huang2024collective, bai2022constitutional}, and jurisprudential concepts such as precedent and legal interpretation for case-based alignment and specification design~\citep{caputo2024alignment,kolt2026legal}. We provide a broader mapping of connections between normative traditions and technical mechanisms in Appendix~\ref{app:ext_rel_work}.

\paragraph{Typologies and property spaces in political and social sciences.}
Our approach follows the tradition of typological analysis in political and social sciences, where multidimensional property spaces are used to form concepts and distinguish theoretically meaningful types~\citep{barton1955concept, elman2005typologies, george2005case, collier2012putting}. This process decomposes variation into underlying dimensions whose cross product constitutes a property space, and thereby also exposes combinations that are not reflected by existing classifications. Importantly, combinations in this property space that are theoretically possible but unoccupied can themselves be analytically informative.

\paragraph{Existing AI alignment and governance surveys.}
Recent surveys of AI alignment are primarily focused on individual subcategories of technical approaches (e.g., value pluralism) and accordingly organize systems according to technical mechanisms. For example, \citet{sorensen2024roadmap} distinguish Overton, steerable, and distributional pluralism, while other frameworks distinguish approaches according to how preferences or perspectives are represented and aggregated.
We instead construct a \textit{property space} \citep{collier2012putting} from recurring dimensions of normative institutions, described next.
\section{A Normative Design Space for AI Alignment and Governance}
\label{sec:taxonomy}

\begin{figure*}[t]
    \centering
    \includegraphics[width=\textwidth]{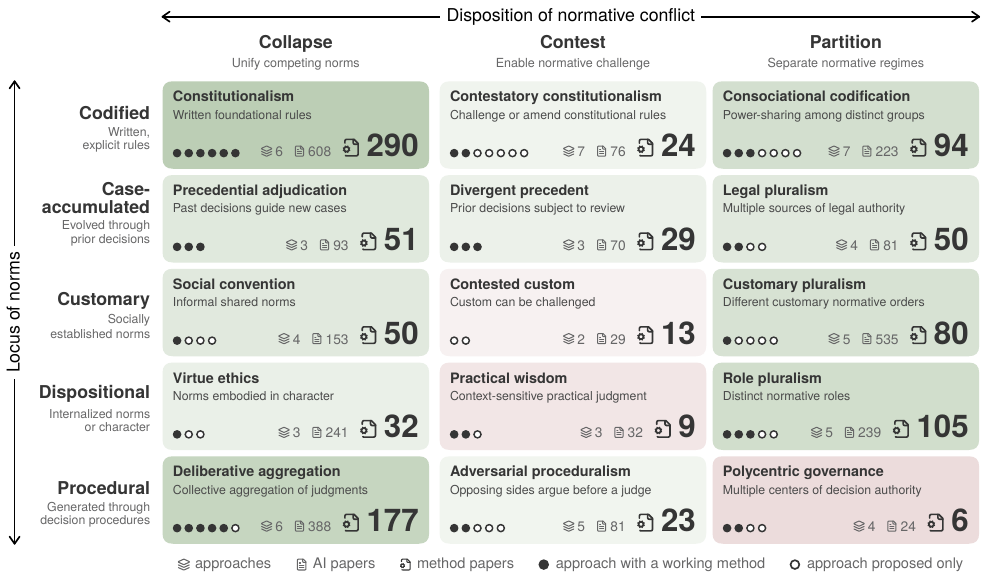}
    \caption{\textbf{Our Normative Design Space.} The two axes, \textit{locus of norms} (rows) and \textit{disposition of normative conflict} (columns), yield fifteen \textit{regimes} (cells). The third axis, authority over norms (Figure~\ref{fig:overview}), varies within regimes and is reported in Section~\ref{subsec:authority}. Each cell represents a regime (e.g., Constitutionalism), with statistics from our corpus: (\figicon{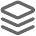})~the number of distinct approaches in the encyclopedia (i.e., families of papers that share a design) within the regime, (\figicon{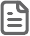})~the number of papers in the regime from the AI literature, and, in large type, (\figicon{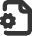})~the number of method papers among them, i.e., papers that specify and demonstrate a technical mechanism (Appendix~\ref{app:prop_space_details}). Each dot is one approach, filled if at least one of its papers is a working method and empty if the approach has only been proposed. Cells are shaded from rose (few method papers) to green (many), on a log scale. The counts reflect published work and should primarily be understood as relative sizes of regimes, not exact or exhaustive paper counts (Section~\ref{sec:limitations}).
    }
    \label{fig:taxonomy}
\end{figure*}

In order to map work in AI alignment and governance to the traditions they draw on, we create a property space, which we refer to as the normative design space, defined by the three dimensions in Figure~\ref{fig:overview}: the \textbf{locus of norms}, which indicates where the norms that bind a decision reside prior to the moment of decision, the \textbf{disposition of normative conflict}, which indicates what happens when those norms conflict---whether the conflict is resolved, kept open, or routed around---and the \textbf{authority over norms}, which indicates who may write, interpret, and change them. 
The dimensions themselves are derived by studying prominent themes in the literature: we first survey published AI alignment and governance works to identify recurring normative traditions they draw on. Second, we apply conceptual substruction~\citep{barton1955concept}: the ``procedure of finding, for a given system of types, the attribute space in which it belongs and the reduction which has been implicitly used''~\citep[p.~132]{lazarsfeld1937some}.
We decompose overlapping surface categories into the underlying attributes that distinguish them to identify a final set of dimensions that organize the property space. 

Whereas functional reduction in traditional property-space~\citep[pp.~127--128]{lazarsfeld1937some} removes combinations that do not occur in practice, we retain them, since we are interested in gaps in the literature; such sparsely populated parts of the space point to underexplored architecture domains. 
We choose to focus on normative conflict instead of other properties (e.g., transparency or accountability) because the traditions that alignment draws on were developed in large part to govern disagreement (Section~\ref{sec:introduction}), and because coders place methods in it with substantial agreement (Appendix~\ref{app:agreement}).

To collect an initial sample of relevant literature (Appendix~\ref{app:collection}), we use keyword searches of a lexicon of alignment-related words, as well as reference lists of comprehensive surveys~\citep{shen2023large, ji2023ai, lu2025alignment}. Per \citet{petersen2008systematic}, we extract normative concepts and keywords from each record, which, when unified across studies, show where surface categories overlap. Substruction then decomposes them into the attributes that most distinguish each category. We then do a systematic search of arXiv and OpenAlex, extended by three rounds of citation chaining of each initial paper. Our resulting corpus contains 3,056 records that propose, build, evaluate, or analyze a mechanism related to normative alignment and governance. There are 1,033 technical method papers, and a subset of 192 records, which are human-annotated, forms the encyclopedia that we release with this paper. Full collection and inclusion criteria, as well as statistics, are provided in Appendix~\ref{app:prop_space_details}, and the terminology we use is defined in Appendix~\ref{app:terminology}.



\subsection{Dimensions of the Property Space}
\noindent Since the dimensions are derived from legal and philosophical traditions, we describe them in the terms of these traditions. A \emph{case} is a specific situation in which an AI system needs to act, its \emph{decision} is what it does in that case, and a \emph{norm} is any standard that guides that decision, regardless of its form (e.g., a rule, a precedent, or a character trait).\footnote{Even though large language models are the dominant architecture today, these definitions do not depend on architecture and apply to AI systems in general (e.g., reinforcement learning agents or multi-agent systems).}

\subsubsection[Locus of Norms]{Locus of Norms}
\label{subsec:locus}

\noindent The \emph{locus} of a norm refers to where it resides before the decision it binds is made. We define five broad categories of these in our space:

\begin{enumerate}
    \item \textbf{Codified.} Norms are stated as explicit rules in a written specification that is set before any particular case arises~\citep{hart1961concept}.
    \item \textbf{Case-accumulated.} Norms reside in a growing body of past decided cases. Each new case is decided by reference to these earlier decisions~\citep{levi2013introduction, jonsen1988abuse}.
    \item \textbf{Customary.} Norms reside in regularities of practice. They are not authoritatively stated, but arise through participation and are enforced by the expectations of others~\citep{burke1986reflections, lewis2008convention}.
    \item \textbf{Dispositional.} Norms reside in the system's character. They take the form of moral dispositions (e.g., honesty or care) that guide its actions without any rule to consult~\citep{aristotle1925ethics}.
    \item \textbf{Procedural.} Norms are what a specified procedure (e.g., a vote, a deliberation, a debate) yields at the moment of decision~\citep[cf.][]{habermas1996between}.
\end{enumerate}

\noindent The categories differ in whether norms are specified before the decision-making process, and if so, how they are maintained. Approaches that fall into codified and case-accumulated categories rely on external pre-set rules or prior decisions made in similar contexts. Customary and dispositional approaches instead rely on norms embedded in internalized behavior of parties and shared practices. Procedural approaches differ from both in that they determine what should be done through the decision-making process itself. These distinctions are important because where the norms lie impacts how they can be viewed, interpreted, challenged, and revised by different authorities. We note that a single method may combine several categories, but we classify it according to the one primary mechanism that determines the relevant governance norms.

\subsubsection{Disposition of Normative Conflict}
\label{subsec:disposition}

\noindent Our second dimension refers to ways of dealing with \emph{normative conflicts}, i.e., when two or more norms recommend incompatible actions. It differs from \emph{normative ambiguity}, where the applicable norms leave the right action open and can be filled in by the locus categories above (e.g., by precedent, custom, the system's character, or a procedure). For the disposition of normative conflict, we find the following categories:

\begin{enumerate}
    \item \textbf{Collapse.} Competing norms are resolved into a single governing outcome or ranked priority ordering and the losing norms have no further mechanism to subsequently challenge or revise the resolution.\footnote{Practically, most existing systems in this category resolve conflicting norms into a single output, without preserving the disagreement that produced it. Some systems acknowledge the conflict but still collapse it: they resemble the ``much more disaggregated accounting'' that \citet[p.~843]{sunstein1994incommensurability} recommends where regulation would otherwise be judged on a single metric, an accounting that ``exposes to public view the full set of effects''; in our terms, this still collapses conflict. Constitutional practice also offers alternatives to a strict ranking. Under proportionality analysis (e.g., in Canada), a right may be limited only as far as needed to serve a competing one~\citep{barak2012proportionality}. The limited right thus keeps some force.}
    \item \textbf{Contest.} Competing norms are preserved and can influence decisions even after an initial resolution. This means that mechanisms for keeping alternatives open exist (e.g., processes for appeal or amendment) in order to challenge decisions and revise existing norms~\citep{pettit1997republicanism, mouffe2000democratic}.
    \item \textbf{Partition.} Competing normative frameworks are kept intact. Each is authoritative within its own domain, and a system determines which framework applies to individual cases (e.g., through context-dependent assignments or jurisdictional rules)~\citep{savigny1867system, lijphart1977democracy, walzer1983spheres}.\footnote{Partition does not eliminate conflict but relocates it to cases in between norms or precedent. This is where the sorting rule decides which norm takes priority, which is a problem known in law as choice of law~\citep{savigny1867system} (cf.~\citealp{de2002toward} on interlegality).}
\end{enumerate}

\noindent The categories classify methods as to how they handle normative conflict across the whole method, rather than at a single stage of training or inference. For instance, a reward model utilizes minority judgments at training time but absorbs them into a single score at inference time: what matters is whether the overridden norms retain a meaningful mechanism to influence or challenge subsequent decisions. Where different stages of a method might fall into different regimes, we assign a category to the method according to its defining contribution and record the other stages as secondary placements (Appendix~\ref{app:placement}).

\paragraph{On incommensurability.}

The distinctions between the disposition categories matter especially when competing norms are \emph{incommensurable}, meaning they cannot be reduced to a single common measure. The options that bear them can then be incomparable: neither option is better, yet they are not equally good, as a small improvement to one would not necessarily make it better than the other (\citealp{raz1986morality}; see \citealp{andersson2025sep} for a more thorough overview).\footnote{We use \emph{incommensurable} for abstract values (e.g., helpfulness and harmlessness) and \emph{incomparable} for the options that bear them (e.g., two candidate responses). Usage in the literature varies~\citep{chang1997introduction, andersson2025sep}.}
In incommensurable cases, selecting an action may not fully resolve the underlying normative disagreement. Even so, the system has to make a decision in the case (e.g., provide a single response for the chat). Whether the competing norms are then collapsed, remain open to contestation, or are maintained in separate frameworks is a consequential design choice.
Collapse usually works through a complete ordering of the options---whether achieved through a weighted sum of component values (see \citealp{anderson1993value} and \citealp{sunstein1994incommensurability} for critiques) or a strict priority among principles---under which the rejected options are plainly worse, although a system can also choose among incomparable options and still collapse conflict by foreclosing review. Where values are incommensurable, no such ordering exists. And so, if a decision is still made, it leaves a remainder~\citep{williams1965ethical, williams1981conflicts}, a loss that the chosen option does not cancel and that collapse erases. This distinguishes \emph{optimization}, which picks an option that is at least as good as every other, and hence needs a complete ordering, from \emph{maximization}, which picks an option that no other option beats, and hence tolerates incomparable ones~\citep{sen1997maximization}. A system that maximizes may keep a record of the unbeaten options open for later, which would be one form of contest. Contest and partition draw on two prominent responses to such value conflict in the pluralist tradition. Contest treats this conflict as a permanent condition to be governed rather than settled once and for all~\citep{berlin1969four, pildes1990slinging, mouffe2000democratic}, and aims to keep it constructive rather than destructive~\citep{deutsch1969conflicts, stray2023algorithmic}. Partition rejects the comparison altogether, applying different decisions in different spheres, governed by their own norms~\citep{walzer1983spheres, anderson1993value}.

\subsection{Authority over Norms}
\label{subsec:authority}

\noindent The \emph{authority} over a norm is who may write, interpret, and change it, i.e., who holds what \citet{hart1961concept} calls the secondary rules of recognition, adjudication, and change. Notably, these may belong to different actors; those who provide a norm (e.g., participants who propose principles) need not be those who adopt, interpret, and revise it (in most cases the developer). It is distinct from the locus: two systems can follow the same constitution and differ only in this respect, for example when one is maintained by its developer and the other is overseen by an independent body. For authority over norms, we find the following categories:

\begin{enumerate}
    \item \textbf{Developer.} The organization that builds or deploys the system sets and changes its norms, much as the designer of a mechanism sets the rules under which others act~\citep{hurwicz1973design}, those who write code govern its users~\citep{lessig1999code}, and platforms govern their users' speech~\citep{klonick2018new}.
    \item \textbf{External institution.} A body outside the developer (e.g., a legislature, a court, or a regulator) sets the norms for the system to follow. Its authority is derived from a legal or institutional order~\citep{hart1961concept}, as in proposals to align systems to law~\citep{kolt2026legal}.
    \item \textbf{Affected public.} The people affected by the system (e.g., its users, a community, or a sample of the public) set its norms, on the principle that those affected by a decision should have a say in making it~\citep{goodin2007enfranchising, habermas1996between}.
    \item \textbf{System itself.} The system generates or revises its own norms (e.g., by evolving its own constitution~\citep{kumar2026evolving}), including when it consists of several AI agents. This resembles how norms arise from the practice of those they bind in custom and convention~\citep{hayek1973law, lewis2008convention}, or from a person's own practical judgment~\citep{aristotle1925ethics}.
\end{enumerate}

\noindent The categories are separated by two questions. First, are the norms set by people or by the system they bind? If by the system, authority lies with the system itself. Otherwise, where does the authority of those who set them come from: from building or deploying the system (developer), from an office outside the developer (external institution), or from being affected by the system (affected public)? These distinctions are critical because they determine who can hold the system accountable, and on what claim (Appendix~\ref{app:categories}).

\noindent Unlike locus and disposition, authority is rarely fixed by a method. Constitutional AI, for instance, works the same whether the principles of its constitution are supplied by the developer~\citep{bai2022constitutional}, by a sample of the public~\citep{huang2024collective}, or by the system itself at inference time~\citep{zhan2025spri} (Figure~\ref{fig:overview}b). We therefore code authority for each method paper as instantiated in its experiments, i.e., by who supplies the norms, and record separately whether the method fixes it, i.e., whether its contribution depends on who supplies the norms (e.g., a procedure for public input) or would run unchanged with norms from another source. Because most methods do not specify authority over norms, we place methods in regimes by locus and disposition, and, where applicable, report authority options within each regime.

Among the surface categories, only mechanism design places authority with the designer; the others place it with institutions, with the public, or with those the norms bind (Table~\ref{tab:app_substruction}). Among the methods in the encyclopedia, by contrast, 65 of 80 leave authority open, and in their experiments it is most often held by the developer (41) and least often by an external institution (5; Table~\ref{tab:app_authority}), whose norms (e.g., statutes or court decisions) the methods draw on but do not let it revise. The methods that do fix authority place it with the affected public or with the system itself. Having the public supply the norms does not by itself keep disagreement open: $65\%$ ($17$ / $26$) of the methods whose experiments source their norms from the affected public still collapse conflict.

Figure~\ref{fig:cumulative} in Appendix~\ref{app:stats} traces how the number of methods for each locus and each disposition has grown over time. Figure~\ref{fig:kinds} breaks each regime's literature down by the kind of contribution it makes.


\section{Case Studies of Normative \twocolbreak Translation in Alignment}
\label{sec:case_studies}

To understand how normative concepts are translated into technical systems, we study three representative alignment methods as case studies, chosen for their wide adoption. For each, we examine (a) its regime within our taxonomy, (b) the normative traditions and concepts it draws on, (c) whether the approach preserves, partially preserves, or omits these concepts, and (d) how the conceptual differences may affect the resulting regime and people's expectations of it. Throughout, we distinguish the connections that the source works claim themselves from those that we identify. Across the encyclopedia, translation is rarely complete. Of the $96$ concepts that the approaches' own sources claim or imply, only $10\%$ ($10$ / $96$) are fully carried over, and a further $102$ concepts are not claimed at all (Table~\ref{tab:app_claim_presence}).


\subsection{Constitutional AI and Constitutionalism}

Constitutional AI~\citep{bai2022constitutional} and the methods that build on it guide model behavior through an explicit set of principles that a model should follow, codified in a single artifact, often called the constitution or the model specification~\citep{claude_constitution, openai2026modelspec}. This artifact, framed as an authoritative source of guidance, is then used to guide or evaluate model behavior during alignment training. In our taxonomy, this instantiates the regime of \textbf{codified norms} and \textbf{collapsing conflict}, given that normative guidance is pre-specified in a written artifact, and conflicts between principles are resolved at the time of a model generating a response with no mechanism for challenge or revision. Moreover, authority over these norms lies with whoever writes the constitution. In the original method, this is the developer~\citep{bai2022constitutional}; in Collective Constitutional AI, the norms are supplied by a sample of about $1{,}000$ U.S.\ adults, who proposed and voted on statements that the developer then turned into a constitution~\citep{huang2024collective}. This variation changes the source of the judgments that inform the written specification but does not transfer final authority over the adoption of the principles, their interpretation, and any revision mechanisms.

Constitutional AI explicitly invokes an important part of the language and structure of constitutionalism. In legal and political theory, however, constitutionalism involves more than the codification of rules.\add{\footnote{Constitutions, and the ways they are made, vary widely. The United Kingdom's, for example, is largely unwritten. Here, we refer to the written constitutions of liberal democracies.}} It couples rules with frameworks to interpret, apply, contest, and revise them~\citep{hart1961concept, dworkin1988law}, i.e., with what \citet{hart1961concept} calls secondary rules of recognition, adjudication, and change. These functions matter because written specifications and rules cannot fully specify their application in different contexts.
Currently, developers interpret constitutional rules through annotation guidelines, behavioral policies, and evaluation rubrics, and importantly, these details are kept internal, and not subject to external engagement, revision, or contestation. 
Furthermore, institutional frameworks for revising the constitution do not exist. While developers do revise their model's constitution, it is not conducted through a defined procedure with precise mechanisms for precedent, appeal by stakeholders, the public, or external authorities. There is also no public channel through which individuals can contest specific interactions against a constitution (for example, when they believe the interaction was not faithful to it) and have it reviewed. Revision and contestation are concepts of the neighboring regime of Contestatory constitutionalism, and we return to them in Section~\ref{subsec:worked-example}.

As a result, the normative structure of Constitutional AI is not consistent with constitutional governance as it is conventionally understood.
A fixed specification, without the surrounding institutional apparatus, separates the normative text from its realization. The translation preserves the codification of normative principles, but omits the procedures through which constitutional authority is interpreted, challenged, or amended. Since \citet{bai2022constitutional} do not claim these concepts, they are omissions rather than shortfalls (Table~\ref{tab:app_examples}).
We are not suggesting that this translation is necessarily defective or negative. Specifying norms explicitly in a constitution (using natural language as opposed to, say, a neural network-based adapter) makes normative guidance understandable to humans, even those who are not involved in the AI's development. 
But this selective translation is important to consider since it changes how normative authority operates. Although written specifications allow for transparency and explicit documentation of principles, the authority to interpret or revise them still remains with the developer, rather than distributing authority into institutional roles as in governments~\citep{marshfield2023america}.\footnote{The process of writing a constitution is currently left largely to the discretion of its authors, who may, but are not required to, consult other stakeholders. Political constitutions, by contrast, have increasingly had to earn their legitimacy through broad participation, as in Iceland and Chile~\citep{frazier2022crowdsourced, albert2025should}. Iceland's draft drew on a citizens' assembly. Neither draft was adopted. To the best of our knowledge, no major model aligned through AI constitutionalism currently allows individuals outside the authoring organization to contest or directly amend its constitution.} 
Additionally, the term \textit{constitution} may lead the general public to assume the same safeguards associated with constitutional governance, or, if nothing else, may sound familiar and arguably carry a favorable connotation. While this can help engage laypeople in AI governance, it borrows the legitimacy of political constitutions, which may be misleading.


\subsection[Preference-based Alignment and Social Choice]{Preference-based Alignment and Social Choice}

Preference-based alignment uses human judgments to train reward models, which then steer the outputs of AI systems toward an approximation of aggregate preferences~\citep{christiano2017deep, ouyang2022training}. In our taxonomy, this instantiates the regime of \textbf{procedural norms} and \textbf{collapsing conflict}. Standard RLHF does not model the plurality of its annotators explicitly and, therefore, fails our plurality criterion (I2; Table~\ref{tab:app_criteria}), and competing preferences in datasets are aggregated and collapsed into learned policies. Authority over norms typically rests with developers, who choose the annotators, the preference elicitation procedures, and the aggregation rules and optimization methods. 

Conceptually, these ideas have roots in social choice theory, which asks how individual preferences should be aggregated into a collective decision~\citep{arrow2012social, conitzer2024social}, and, more distantly, in utilitarianism~\citep{bentham1994principle, mill2011utilitarianism}. However, most technical frameworks for preference optimization do not explicitly claim to implement these traditions. Social choice methods highlight how different aggregation rules produce different collective outcomes and the choice of rule reflects judgments about representation, fairness, and whose preferences are weighted. This perspective provides a normative lens to categorize preference-learning pipelines into our taxonomy without directly equating them with concepts.

The technical translation preserves individual judgments at input time, as the comparative judgments of annotators are preserved in the data.\footnote{Concretely, the data are relative judgments, collected from annotators who are most often shown two or more model responses and asked which they prefer or to rank them~\citep{christiano2017deep, ouyang2022training}.} However, these judgments ultimately feed into a single reward function, ranking, or model policy, which represents only the aggregate of the population's choices. Furthermore, an annotator's preference among multiple options hides the reasons behind the choice and how strong the preference is~\citep{hausman2017economic}.
Thus plurality upstream (in data collection and training) is collapsed downstream (at inference time) and does not afford individuals authority over the deployed system's behavior. The translation therefore omits procedures that determine how preferences are weighed or how affected parties can challenge the learned objectives. These functions were not claimed by the original method and thus represent omissions rather than shortfalls.

The central consequence of this is that plurality of judgments at the source may not result in plurality in the resulting system: when methods resolve diverse preferences into an aggregate policy, there is no mechanism for continuing influence of diverse preferences. Decisions about preference collection and aggregation can shape whose values are prioritized in the resulting system, and those affected do not have authority over these decisions. This does not imply that preference aggregation is inherently undesirable, since some parts of the process are important for reasons of computational feasibility. However, it illustrates how technical choices about aggregation can function as normative choices about representation and decision-making authority that are important to consider.

\subsection{Collective Deliberation and Deliberative Democracy}


Deliberation-based alignment methods explicitly incorporate people's input as a form of democratic participation to influence alignment training~\citep{huang2024collective} or create community forums~\citep{meta2023communityforum}. When a procedure aggregates judgments into a single collective outcome, this instantiates the regime of \textbf{procedural norms} and \textbf{collapsing conflict}; but when competing positions remain open to challenge, it may occupy \textbf{procedural norms} and \textbf{contesting conflict}.
When it supplies the principles of a written specification, as in Collective Constitutional AI~\citep{huang2024collective}, Constitutionalism is its secondary placement (Appendix~\ref{app:placement}).
These approaches may draw normative input from the participating public, but the authority to adopt and revise the resulting policy remains with the developers. 
How much authority the public actually holds, however, depends on three separate questions: whose judgments are solicited, whether participants can exchange reasons and reconsider their views, and what they are empowered to decide. Some methods only collect opinions of individuals, others enable active participation, and few, if any, let individuals revisit a decision once the system acts on it.

These approaches draw on ideas associated with deliberative democracy and democratic participation, which give individuals the opportunity to participate in decision making, as well as to reason about and challenge collective goals~\citep{habermas1996between}. 
In most cases, the technical translation preserves the collective judgments of participants and opportunities for public input. Some only partially preserve deliberation by restricting what can be deliberated (e.g., reasoning or revision of certain judgments). However, the translation omits the framework through which collective judgment remains authoritative over time. For example, in Collective Constitutional AI, public judgments can construct constitutions, but developers retain control over translating those into governing principles~\citep{huang2024collective}, while other methods aggregate participant judgments into a collective objective~\citep{bakker2022fine}.
Such procedures do allow for public participation, but they do not combine representative judgments with a standing channel to deliberate and contest decisions later at multiple stages of the alignment pipeline.

One direct consequence is that public participation does not, by itself, keep disagreement open. For example, \citet{bakker2022fine} generate candidate consensus statements for groups of participants with diverse opinions. A reward model predicts how much each participant would agree with each candidate statement, and the statements are then ranked by a social welfare function that the researchers choose. The resulting statement may accommodate diverse views, but the outcomes are still selected by developers, and no mechanism allows for further deliberation or revision of the judgments. More concretely, even though the normative inputs are more representative, the affected public has no influence on later decisions.
This motivates analyzing authority over norms and the disposition of conflict separately, since who contributes to norms and how conflicts between norms are governed are separate design choices.

\subsection{The Consequences of Translation Gaps}

Across these examples, technical alignment methods tend to preserve the aspects of normative traditions that can be readily implemented as computational mechanisms. Constitutions become specifications, heterogeneous preferences become aggregation problems, and collective input or deliberation becomes a procedure for producing training signal or governing rules. Other institutional functions of these traditions are less consistently incorporated. This perhaps follows from design choices made to engineer complex computational systems. However, it is rarely made explicit that this translation also shapes the normative architecture of the resulting system. In particular, the resulting system cannot represent authority or disagreement in the way the institutions of the original tradition do.

What follows when disagreement is not preserved? First, there is no recourse. A user or community whose experience is at odds with their expectations of the model's behavior has no channel through which to contest the decision and potentially reopen it. Minority positions may hence be overridden without a trace. Second, only the developer can correct the system. Misaligned behaviors persist until the developer notices them, as affected parties cannot trigger corrections or formally contest decisions. Third, the legitimacy of the system's behavior rests on the author of its norms, which is at present most often the developer.

Who could arbitrate this instead? Constitutionalism and deliberative democracy offer several candidates. One is an external institution (e.g., a court or an independent oversight body~\citep{klonick2020facebook}), whose authority does not derive from the developer. Another is the affected public, through standing channels rather than one-time participation exercises, although direct public decision-making has failure modes of its own (e.g., ballot initiatives that lock in a policy for decades). A third is a combination of the two, as in constitutional review. The methods in the encyclopedia have explored the first of these the least (Figure~\ref{fig:overview}b; Section~\ref{subsec:authority}).
These findings do not suggest that technical alignment methods must reproduce the full institutions of the original traditions.
Rather, making these choices visible and explicit would clarify which normative concept a system actually upholds and provide a basis for evaluating existing methods and exploring alternative design choices for alignment systems. 

\section{Expanding the Normative Design Space}
\label{sec:expanding_design}

The case studies in Section~\ref{sec:case_studies} show how \textbf{translation gaps} arise when alignment methods only partially implement the normative concepts they draw on, often resulting in the system representing a different normative concept altogether. Here, we discuss a complementary problem: that \textbf{coverage gaps} arise when comparatively few methods explore particular combinations of normative properties. 
These gaps are not unrelated: the normative properties that tend to be omitted in translation are often those that fall into underexplored regimes in our design space.
Our goal is to illustrate how some underexplored traditions nevertheless offer concepts that could benefit alignment systems if translated correctly.

We divide coverage gaps into two categories. (1) \textit{Technical gaps} arise when machine learning systems cannot yet feasibly implement mechanisms to handle conflict or allow for normative authority that a regime requires. (2) \textit{Institutional gaps} arise when alignment systems omit larger institutional functions such as contestation, appeal, precedent, or jurisdiction, because authoritative third parties to carry them out simply do not exist. Both kinds of gaps point to concrete directions for improving existing methods and for building new ones.
We first discuss the gaps among contest or partition methods (Sections~\ref{subsec:expanding-contest} and~\ref{subsec:expanding-partition}) and frame each as a set of technical questions for computer science and institutional questions for law and political science. We then sketch one example, adding appeal to Constitutional AI (Section~\ref{subsec:worked-example}). Finally, we discuss the gap in authority over norms (Section~\ref{subsec:expanding-authority}).


\subsection{Preserving Disagreement through Contestation}\label{subsec:expanding-contest}
Mechanisms for contestation, i.e., for preserving disagreement through institutional challenge mechanisms, are largely underexplored in existing alignment methods. Only $9\%$ ($98$ / $1{,}033$) of the methods in our corpus allow for contesting conflict, compared to $58\%$ ($600$ / $1{,}033$) that collapse it (Figure~\ref{fig:taxonomy}; Appendix~\ref{app:stats}). Existing methods might incorporate disagreement as input data to training or evaluation, but comparatively few provide mechanisms for diverse preferences to influence decisions after being aggregated and resolved. This resolution often washes away individual or minority viewpoints, and as a result, the final system has no artifacts of the original disagreement.
Few institutional mechanisms for preserving conflict exist. One example is red-teaming, in which opposing parties (e.g., human evaluators) search for failures in a trained model. However, the findings of red-teaming are generally incorporated into subsequent updates to model training, rather than maintained as an evolving mechanism of ongoing contestation.

Contestatory approaches suggest an alternative: methods that preserve disagreement and the ability to contest decisions should allow governing principles or model outputs to be challenged. They should also let these challenges influence the model's future behavior through learned mechanisms. Developing these mechanisms raises both technical and institutional research questions. On the technical side, new mechanisms need to be developed to record contested decisions, evaluate them, and incorporate them into future behavior without inconsistencies, safety, or performance compromises. On the institutional side, developers need to determine what parties are allowed to challenge decisions, how they decide to resolve competing claims, and how to distribute revision authority to involved parties. These questions connect alignment research to work on AI governance, such as institutional accountability and contestable AI~\citep{lyons2021conceptualising, alfrink2023contestable}, allowing for concrete normative mechanisms to be embedded into alignment pipelines.  

\subsection{Maintaining Distinct Normative Frameworks through Partition}\label{subsec:expanding-partition}
The second gap we see is in methods that partition conflict, i.e., keep several normative orders intact within a single AI system, each authoritative in its own domain (Section~\ref{subsec:disposition}). They are more common than methods that contest conflict and make up $32\%$ ($335$ / $1{,}033$) of the methods in our corpus. However, they are concentrated in three regimes. Of these methods, $83\%$ ($279$ / $335$) fall in Role pluralism ($105$), Consociational codification ($94$), and Customary pluralism ($80$). In these regimes, the system typically switches between sets of norms depending on the case (e.g., a persona chosen by the user, the norms of a given culture, or the policy of a given organization or region). Meanwhile, Polycentric governance, in which several centers hold decision authority~\citep{ostrom1961organization, ostrom2010beyond}, contains only six methods, the fewest of any regime.

In political institutions, partition is implemented through mechanisms such as jurisdiction and choice-of-law rules, which decide which normative order governs a particular case. Existing alignment methods sometimes adapt model behavior according to a user's role and cultural context, or apply different sets of norms at different stages of the training pipeline. For example, a constitution can shape a model's behavior during training, while a separate safety policy is enforced at deployment by a classifier~\citep{inan2023llama}. These approaches illustrate the possibility of context-dependent normative frameworks. However, this separation is neither systematic nor comprehensive across the types of norms we might require. It also lacks a jurisdiction rule, i.e., a rule that decides which set of norms governs a given case. Operator and user permissions and regional policy variants at deployment come closest to such a rule, but the developer sets them, and they cover only some norms.

Future alignment systems could explore architectures that keep distinct constitutions, community-specific norms, and contextual or domain-specific policies along with explicit mechanisms that determine which applies. Building such a system introduces technical questions about how normative frameworks are represented, how conflicting requirements are handled, and how the partitioned authorities interact. It also raises institutional questions about who assigns jurisdiction and how overlapping authority and conflicts between normative orders are resolved. We highlight that partition should not be viewed as eliminating normative conflict. Instead, it changes where the conflict is addressed. Systems must determine which normative orders govern which decisions. This makes the governance and design of such rules in alignment systems an important subject of future research.

\subsection{Example: Constitutional AI with Appeal}\label{subsec:worked-example}
To make one of these directions concrete, consider moving Constitutional AI~\citep{bai2022constitutional} from the regime of Constitutionalism (codified norms and collapsing conflict) to that of Contestatory constitutionalism (codified norms and contesting conflict). The constitution as a codified artifact, its training into the weights, and inference-time enforcement would largely stay the same. The primary difference would be that a losing norm would be preserved after the system acts. This could be achieved with three interventions, for example. (1) \textit{Appeal}: a user can dispute a response and identify the constitutional principles they believe were misapplied. (2) \textit{Adjudication}: an adjudicator (e.g., a human panel, a model, or both) rules on the appeal and states its reasons, as a court's opinion does. An upheld appeal corrects the misapplication or sets a precedent for how to apply the principle, and the adjudicator stores a record of past rulings so that similar cases can be decided consistently. (3) \textit{Amendment}: a separate decision, triggered when a principle is repeatedly misapplied or overturned, revises it in the constitution used for future training. Safety-critical principles could be exempt from amendment, so that appeals cannot be used to wear down safety norms over time, while users could still appeal whether such a principle applies to their case.

Such a system could be evaluated with various measures designed specifically for these processes. For example, a \textit{correction rate}, i.e., the share of upheld appeals after which the system's behavior changes on similar cases, could serve as the primary metric for ensuring the appeal mechanism is effective. Secondary metrics could include \textit{consistency}, i.e., the agreement between rulings on similar cases, and the \textit{rejection rate}, i.e., the share of appeals that are rejected.

\subsection{Distributing Authority over Norms}\label{subsec:expanding-authority}
The third dimension of the design space, authority over norms, also shows a gap. Only $6\%$ ($5$ / $80$) of the methods in the encyclopedia place authority over norms with an external institution (Table~\ref{tab:app_authority}). These methods generally draw on norms established by third-party governance bodies (e.g., statutes or court decisions). However, none of them gives the institution a role in later revisions of the system's norms. This distinction is important to note because the source of normative input is not necessarily the final normative authority, especially if they are not involved in later decision making in the system. Future work could investigate how authority over these different aspects, i.e., the specification, interpretation, and revision of norms, might be distributed across developers, independent evaluators, governments, and the general public. 

Taken together, the gaps in the design space illustrate how some unexplored areas can inform technical research with different institutional arrangements. Our analysis does not imply that sparse areas will necessarily result in superior systems; some might be technically infeasible or impractical for certain contexts. However, they provide alternative ways to implement normative concepts toward improving the behavior, alignment, and governance of AI systems.

\section{Limitations}
\label{sec:limitations}

Our analysis has several limitations. First, while our corpus was constructed through a systematic search, it may miss some works (Appendix~\ref{app:search}), and it cannot include unreleased methods from private labs. Our numbers are therefore relative. When we describe a regime as sparse, we mean that it contains few methods relative to other regimes after a targeted search. Second, coding was carried out by human coders aided by LLMs, which proposed initial codes that the coders reviewed and revised. LLMs also screened the search results and assigned a contribution kind and a regime to each record found only by the search. A human second screener agreed with this screen on $86.5\%$ ($173$ / $200$) of a blind sample ($\kappa = 0.70$). For locus, disposition, contribution kind, and translation, agreement between two coders ranges from $\kappa = 0.69$ to $1.00$ (Appendix~\ref{app:agreement}). Keywording and authority over norms were coded by a single coder, and authority only from the experiments a paper reports. Third, the placement of a method in a regime reflects our reading of its mechanism, which may differ from the paper's own description (Appendix~\ref{app:placement}). That said, we place methods by written rules (Appendix~\ref{app:placement}), and two coders independently agreed on the locus of $100\%$ ($20$ / $20$) and on the disposition of $85\%$ ($17$ / $20$) of the approaches they both coded (Appendix~\ref{app:agreement}). Fourth, we built the taxonomy by substruction (Section~\ref{sec:taxonomy}) rather than by general morphological analysis~\citep{ritchey2022general}, which stipulates the dimensions and their values in advance.

\section{Conclusion}
\label{sec:conclusions}

AI alignment involves more than formulating training objectives that steer systems toward human values. It also involves deciding how competing values are represented, how disagreements are resolved, and who has authority over the norms governing a system. In this work, we introduce a normative design space organized around three dimensions: the \emph{locus of norms} (where an alignment system's norms reside), the \emph{disposition of normative conflict} (how conflicts among these norms are handled), and \emph{authority over norms} (who writes, interprets, and changes them).
We use this design space to map recent work in AI alignment, yielding three main findings. First, the regimes of the design space are unevenly populated. Constitutionalism alone contains $28\%$ ($290$ / $1{,}033$) of the methods in our corpus, leaving other regimes---which could lead to new advances in alignment---underexplored (Section~\ref{sec:expanding_design}). Most methods also treat normative disagreement as a problem to be resolved away, even when the traditions they draw on argue against it. Of the methods in our corpus, $58\%$ ($600$ / $1{,}033$) collapse conflict, and only $9\%$ ($98$ / $1{,}033$) contest it. Second, $81\%$ ($65$ / $80$) of the methods in the encyclopedia leave authority over norms open, to be filled by whoever deploys them (Section~\ref{subsec:authority}). Third, alignment methods translate normative concepts only in part. They often preserve some concepts of the traditions they draw on and omit others, leading the resulting system to sometimes represent a different normative concept than what the terminology claimed (Section~\ref{sec:case_studies}). This has consequences for how the resulting systems handle disagreement and who holds authority over their norms. Although this taxonomy is not exhaustive, especially given how quickly AI alignment research develops, it provides a framework for analyzing the methods we document and for making their normative and institutional assumptions explicit.
We believe that this view of alignment points to a broader and necessary research agenda: developing systems that represent diverse viewpoints and handle conflicts among them, with norms and governance frameworks that allow these viewpoints to persist over time.


\needspace{8\baselineskip}
\section*{Acknowledgements}
We thank Chlo\'e Bakalar, Matt Botvinick, Stephanie Chan, Erica Finkle, Kevin Frazier, Jess Holbrook, Kweku Kwegyir-Aggrey, Ifesi Onubogu, Massimo Renzo, Murray Shanahan, Joal Stein, and Jonathan Stray for helpful reviews and discussion.

\newpage
\onecolumn
\bibliographystyle{abbrvnat}
\bibliography{refs}

@misc{bai2022constitutional,
  title        = {Constitutional {AI}: Harmlessness from {AI} Feedback},
  author       = {Bai, Yuntao and Kadavath, Saurav and Kundu, Sandipan and Askell, Amanda and Kernion, Jackson and Jones, Andy and Chen, Anna and Goldie, Anna and Mirhoseini, Azalia and McKinnon, Cameron and others},
  year         = {2022},
  howpublished = {arXiv preprint arXiv:2212.08073},
  url          = {https://arxiv.org/abs/2212.08073}
}

@inproceedings{sorensen2024roadmap,
  title={Position: A Roadmap to Pluralistic Alignment},
  author={Sorensen, Taylor and Moore, Jared and Fisher, Jillian and Gordon, Mitchell L. and Mireshghallah, Niloofar and Rytting, Christopher Michael and Ye, Andre and Jiang, Liwei and Lu, Ximing and Dziri, Nouha and others},
  booktitle={Proceedings of the 41st International Conference on Machine Learning (ICML)},
  series={Proceedings of Machine Learning Research},
  volume={235},
  pages={46280--46302},
  publisher={PMLR},
  year={2024},
  url={https://proceedings.mlr.press/v235/sorensen24a.html}
}

@book{warren1997moral,
  title={Moral Status: Obligations to Persons and Other Living Things},
  author={Warren, Mary Anne},
  year={1997},
  publisher={Clarendon Press},
  address={Oxford}
}

@article{long2024taking,
  title={Taking {AI} welfare seriously},
  author={Long, Robert and Sebo, Jeff and Butlin, Patrick and Finlinson, Kathleen and Fish, Kyle and Harding, Jacqueline and Pfau, Jacob and Sims, Toni and Birch, Jonathan and Chalmers, David},
  journal={arXiv preprint arXiv:2411.00986},
  year={2024}
}

@article{anscombe2020modern,
  author={Anscombe, G. E. M.},
  title={Modern Moral Philosophy},
  journal={Philosophy},
  volume={33},
  number={124},
  pages={1--19},
  year={1958},
  doi={10.1017/S0031819100037943}
}

@book{aristotle1925ethics,
  author={Aristotle},
  title={Nicomachean Ethics},
  note={Translated by W.~D. Ross},
  series={The Works of Aristotle Translated into English},
  volume={9},
  publisher={Clarendon Press},
  address={Oxford},
  year={1925}
}

@article{rahwan2018society,
  author={Rahwan, Iyad},
  title={Society-in-the-loop: Programming the algorithmic social contract},
  journal={Ethics and Information Technology},
  volume={20},
  number={1},
  pages={5--14},
  year={2018},
  doi={10.1007/s10676-017-9430-8}
}

@book{hobbes1885leviathan,
  author={Hobbes, Thomas},
  title={Leviathan},
  edition={Revised student},
  series={Cambridge Texts in the History of Political Thought},
  publisher={Cambridge University Press},
  address={Cambridge},
  year={1996},
  note={Edited by Richard Tuck. Originally published 1651},
  doi={10.1017/CBO9780511808166}
}

@misc{claude_constitution,
  author={{Anthropic}},
  title={Claude's Constitution},
  year={2026},
  url={https://www.anthropic.com/constitution},
  note={Accessed October 20, 2026}
}

@misc{claude_new_constitution,
  author={{Anthropic}},
  title={Claude's New Constitution},
  year={2026},
  url={https://www.anthropic.com/news/claude-new-constitution},
  note={Published January 22, 2026. Accessed October 20, 2026}
}

@book{locke1988treatises,
  author={Locke, John},
  title={Two Treatises of Government},
  edition={Student},
  series={Cambridge Texts in the History of Political Thought},
  publisher={Cambridge University Press},
  address={Cambridge},
  year={1988},
  note={Edited by Peter Laslett. Originally published 1689},
  doi={10.1017/CBO9780511810268}
}

@book{rousseau1997socialcontract,
  author={Rousseau, Jean-Jacques},
  title={The Social Contract and Other Later Political Writings},
  series={Cambridge Texts in the History of Political Thought},
  publisher={Cambridge University Press},
  address={Cambridge},
  year={1997},
  note={Edited and translated by Victor Gourevitch. \emph{Du contrat social} originally published 1762}
}

@book{arrow2012social,
  title={Social Choice and Individual Values},
  author={Arrow, Kenneth J.},
  edition={Third},
  year={2012},
  publisher={Yale University Press},
  address={New Haven, CT},
  note={Originally published 1951}
}

@book{sen2017collective,
  title={Collective Choice and Social Welfare},
  author={Sen, Amartya},
  edition={Expanded},
  year={2017},
  publisher={Penguin},
  address={London}
}

@article{bao2026ai,
  title={{AI} Alignment Breaks at the Edge},
  author={Bao, Han and Huang, Yue and Wang, Xiaoda and Zhang, Zheyuan and Zhou, Yujun and Yang, Carl and Zhang, Xiangliang and Ye, Yanfang},
  journal={arXiv preprint arXiv:2602.20042},
  year={2026}
}

@book{rawls2017theory,
  author={Rawls, John},
  title={A Theory of Justice},
  publisher={Belknap Press of Harvard University Press},
  address={Cambridge, MA},
  year={1971}
}

@article{weidinger2023using,
  title={Using the Veil of Ignorance to align {AI} systems with principles of justice},
  author={Weidinger, Laura and McKee, Kevin R and Everett, Richard and Huang, Saffron and Zhu, Tina O and Chadwick, Martin J and Summerfield, Christopher and Gabriel, Iason},
  journal={Proceedings of the National Academy of Sciences},
  volume={120},
  number={18},
  pages={e2213709120},
  year={2023},
  publisher={National Academy of Sciences}
}

@inproceedings{soares2015corrigibility,
  author    = {Soares, Nate and Fallenstein, Benja and
               Yudkowsky, Eliezer and Armstrong, Stuart},
  title     = {Corrigibility},
  booktitle = {{AAAI} Workshops: Workshops at the Twenty-Ninth {AAAI}
               Conference on Artificial Intelligence},
  publisher = {AAAI Publications},
  address   = {Austin, TX},
  year      = {2015}
}

@incollection{cohen2005deliberation,
  author={Cohen, Joshua},
  title={Deliberation and Democratic Legitimacy},
  booktitle={The Good Polity: Normative Analysis of the State},
  editor={Hamlin, Alan and Pettit, Philip},
  publisher={Basil Blackwell},
  address={Oxford},
  year={1989},
  pages={17--34}
}

@inproceedings{huang2024collective,
  title={Collective constitutional {AI}: Aligning a language model with public input},
  author={Huang, Saffron and Siddarth, Divya and Lovitt, Liane and Liao, Thomas I and Durmus, Esin and Tamkin, Alex and Ganguli, Deep},
  booktitle={Proceedings of the 2024 ACM Conference on Fairness, Accountability, and Transparency},
  pages={1395--1417},
  publisher={ACM},
  year={2024},
  doi={10.1145/3630106.3658979}
}

@inproceedings{ovadya2024democratic,
  title={Position: Democratic {AI} is Possible. {T}he Democracy Levels Framework Shows How It Might Work},
  author={Ovadya, Aviv and Redman, Kyle and Thorburn, Luke and Chen, Quan Ze and Smith, Oliver and Devine, Flynn and Konya, Andrew and Milli, Smitha and Revel, Manon and Feng, Kevin and others},
  booktitle={Proceedings of the 42nd International Conference on Machine Learning (ICML)},
  series={Proceedings of Machine Learning Research},
  volume={267},
  pages={81930--81961},
  publisher={PMLR},
  year={2025},
  url={https://proceedings.mlr.press/v267/ovadya25a.html}
}

@book{scalia2012reading,
  author    = {Scalia, Antonin and Garner, Bryan A.},
  title     = {Reading Law: The Interpretation of Legal Texts},
  publisher = {Thomson/West},
  address   = {St. Paul, MN},
  year      = {2012},
  isbn      = {978-0-314-27555-4}
}

@book{dworkin1988law,
  title={Law's Empire},
  author={Dworkin, Ronald},
  year={1986},
  publisher={Belknap Press of Harvard University Press},
  address={Cambridge, MA}
}

@book{sunstein2018legal,
  author={Sunstein, Cass R.},
  title={Legal Reasoning and Political Conflict},
  edition={Second},
  publisher={Oxford University Press},
  address={New York},
  year={2018}
}

@article{caputo2024alignment,
  title={Alignment as Jurisprudence},
  author={Caputo, Nicholas A.},
  journal={Yale Journal of Law \& Technology},
  volume={27},
  number={2},
  pages={390--473},
  year={2025}
}

@book{llewellyn2016common,
  author={Llewellyn, Karl N.},
  title={The Common Law Tradition: Deciding Appeals},
  publisher={Little, Brown and Company},
  address={Boston},
  year={1960}
}

@article{abiri2024public,
  title={Public Constitutional {AI}},
  author={Abiri, Gilad},
  journal={Georgia Law Review},
  volume={59},
  number={2},
  pages={601--670},
  year={2025},
  url={https://digitalcommons.law.uga.edu/glr/vol59/iss2/5}
}

@article{kolt2026legal,
  title={Legal Alignment for Safe and Ethical {AI}},
  author={Kolt, Noam and Caputo, Nicholas and Boeglin, Jack and O'Keefe, Cullen and Bommasani, Rishi and Casper, Stephen and Cu{\'e}llar, Mariano-Florentino and Feldman, Noah and Gabriel, Iason and Hadfield, Gillian K. and others},
  journal={Transactions on Machine Learning Research},
  issn={2835-8856},
  year={2026},
  url={https://openreview.net/forum?id=BypXEQa7mf},
  note={arXiv:2601.04175}
}

@article{lu2025alignment,
  title={Alignment and safety in large language models: Safety mechanisms, training paradigms, and emerging challenges},
  author={Lu, Haoran and Fang, Luyang and Zhang, Ruidong and Li, Xinliang and Cai, Jiazhang and Cheng, Huimin and Tang, Lin and Liu, Ziyu and Sun, Zeliang and Wang, Tao and others},
  journal={arXiv preprint arXiv:2507.19672},
  year={2025}
}

@article{shen2023large,
  title={Large language model alignment: A survey},
  author={Shen, Tianhao and Jin, Renren and Huang, Yufei and Liu, Chuang and Dong, Weilong and Guo, Zishan and Wu, Xinwei and Liu, Yan and Xiong, Deyi},
  journal={arXiv preprint arXiv:2309.15025},
  year={2023}
}

@article{chalkidis2025decoding,
  title={Decoding alignment: A critical survey of {LLM} development initiatives through value-setting and data-centric lens},
  author={Chalkidis, Ilias},
  journal={arXiv preprint arXiv:2508.16982},
  year={2025}
}

@article{collier2012putting,
  title={Putting Typologies to Work: Concept Formation, Measurement, and Analytic Rigor},
  author={Collier, David and LaPorte, Jody and Seawright, Jason},
  journal={Political Research Quarterly},
  volume={65},
  number={1},
  pages={217--232},
  year={2012},
  doi={10.1177/1065912912437162}
}

@incollection{barton1955concept,
  author={Barton, Allen H.},
  title={The Concept of Property-Space in Social Research},
  booktitle={The Language of Social Research: A Reader in the Methodology of Social Research},
  editor={Lazarsfeld, Paul F. and Rosenberg, Morris},
  pages={40--53},
  publisher={Free Press},
  address={Glencoe, IL},
  year={1955}
}

@article{elman2005typologies,
  author  = {Elman, Colin},
  title   = {Explanatory Typologies in Qualitative Studies of International Politics},
  journal = {International Organization},
  volume  = {59},
  number  = {2},
  pages   = {293--326},
  year    = {2005},
  doi     = {10.1017/S0020818305050101}
}

@article{lazarsfeld1937some,
  title={Some Remarks on the Typological Procedures in Social Research},
  author={Lazarsfeld, Paul F.},
  journal={Zeitschrift f{\"u}r Sozialforschung},
  volume={6},
  number={1},
  pages={119--139},
  year={1937},
  doi={10.5840/zfs193761137}
}

@article{ritchey2022general,
  title={{General Morphological Analysis}: An Overview},
  author={Ritchey, Tom},
  journal={Academia Letters},
  note={Article 4620},
  year={2022},
  doi={10.20935/AL4620}
}

@inproceedings{petersen2008systematic,
  title={Systematic Mapping Studies in Software Engineering},
  author={Petersen, Kai and Feldt, Robert and Mujtaba, Shahid and Mattsson, Michael},
  booktitle={Proceedings of the 12th International Conference on Evaluation and Assessment in Software Engineering (EASE)},
  series={Electronic Workshops in Computing},
  publisher={BCS Learning \& Development},
  year={2008},
  doi={10.14236/ewic/EASE2008.8}
}

@book{levi2013introduction,
  title={An Introduction to Legal Reasoning},
  author={Levi, Edward H.},
  edition={Second},
  year={2013},
  publisher={University of Chicago Press},
  address={Chicago},
  note={Originally published 1949}
}

@book{jonsen1988abuse,
  title={The Abuse of Casuistry: A History of Moral Reasoning},
  author={Jonsen, Albert R. and Toulmin, Stephen},
  year={1988},
  publisher={University of California Press},
  address={Berkeley}
}

@book{burke1986reflections,
  author={Burke, Edmund},
  title={Reflections on the Revolution in France},
  publisher={Hackett},
  address={Indianapolis},
  year={1987},
  note={Edited by J. G. A. Pocock. Originally published 1790}
}

@book{lewis2008convention,
  title={Convention: A Philosophical Study},
  author={Lewis, David},
  publisher={Harvard University Press},
  address={Cambridge, MA},
  year={1969}
}

@book{hayek1973law,
  title={Law, Legislation and Liberty, Volume 1: Rules and Order},
  author={Hayek, Friedrich A.},
  year={1973},
  publisher={University of Chicago Press},
  address={Chicago}
}

@book{pettit1997republicanism,
  title={Republicanism: A Theory of Freedom and Government},
  author={Pettit, Philip},
  year={1997},
  publisher={Oxford University Press},
  address={Oxford}
}

@book{mouffe2000democratic,
  title={The Democratic Paradox},
  author={Mouffe, Chantal},
  year={2000},
  publisher={Verso},
  address={London}
}

@book{savigny1867system,
  author={von Savigny, Friedrich Carl},
  title={Private International Law, and the Retrospective Operation of Statutes: A Treatise on the Conflict of Laws, and the Limits of Their Operation in Respect of Place and Time},
  publisher={T. \& T. Clark},
  address={Edinburgh},
  edition={Second},
  year={1880},
  note={Translated by William Guthrie. Translation of vol.~8 of \emph{System des heutigen r{\"o}mischen Rechts} (1849)}
}

@book{lijphart1977democracy,
  title={Democracy in Plural Societies: A Comparative Exploration},
  author={Lijphart, Arend},
  year={1977},
  publisher={Yale University Press},
  address={New Haven, CT}
}

@book{de2002toward,
  author={de Sousa Santos, Boaventura},
  title={Toward a New Legal Common Sense: Law, Globalization, and Emancipation},
  edition={Second},
  series={Law in Context},
  publisher={Butterworths LexisNexis},
  address={London},
  year={2002}
}

@book{ross1930right,
  author    = {Ross, W. D.},
  title     = {The Right and the Good},
  year      = {1930},
  publisher = {Clarendon Press},
  address   = {Oxford}
}

@book{berlin1969four,
  author    = {Berlin, Isaiah},
  title     = {Four Essays on Liberty},
  year      = {1969},
  publisher = {Oxford University Press},
  address   = {London and New York}
}

@incollection{chang1997introduction,
  author    = {Chang, Ruth},
  title     = {Introduction},
  booktitle = {Incommensurability, Incomparability, and Practical Reason},
  editor    = {Chang, Ruth},
  year      = {1997},
  pages     = {1--34},
  publisher = {Harvard University Press},
  address   = {Cambridge, MA}
}

@book{rawls1993political,
  author    = {Rawls, John},
  title     = {Political Liberalism},
  year      = {1993},
  publisher = {Columbia University Press},
  address   = {New York}
}

@book{habermas1996between,
  author     = {Habermas, J{\"u}rgen},
  title      = {Between Facts and Norms: Contributions to a Discourse Theory of Law and Democracy},
  year       = {1996},
  publisher  = {MIT Press},
  address    = {Cambridge, MA},
  note       = {Translated by William Rehg. Originally published 1992}
}

@book{hart1961concept,
  author    = {Hart, H. L. A.},
  title     = {The Concept of Law},
  year      = {1961},
  publisher = {Clarendon Press},
  address   = {Oxford}
}

@inproceedings{feng-etal-2024-modular,
    title = "Modular Pluralism: Pluralistic Alignment via Multi-{LLM} Collaboration",
    author = "Feng, Shangbin  and
      Sorensen, Taylor  and
      Liu, Yuhan  and
      Fisher, Jillian  and
      Park, Chan Young  and
      Choi, Yejin  and
      Tsvetkov, Yulia",
    editor = "Al-Onaizan, Yaser  and
      Bansal, Mohit  and
      Chen, Yun-Nung",
    booktitle = "Proceedings of the 2024 Conference on Empirical Methods in Natural Language Processing",
    month = nov,
    year = "2024",
    address = "Miami, Florida, USA",
    publisher = "Association for Computational Linguistics",
    url = "https://aclanthology.org/2024.emnlp-main.240/",
    doi = "10.18653/v1/2024.emnlp-main.240",
    pages = "4151--4171"
}

@inproceedings{christiano2017deep,
  title={Deep Reinforcement Learning from Human Preferences},
  author={Christiano, Paul F and Leike, Jan and Brown, Tom and Martic, Miljan and Legg, Shane and Amodei, Dario},
  booktitle={Advances in Neural Information Processing Systems (NeurIPS)},
  volume={30},
  pages={4299--4307},
  year={2017}
}

@inproceedings{ouyang2022training,
  title={Training language models to follow instructions with human feedback},
  author={Ouyang, Long and Wu, Jeffrey and Jiang, Xu and Almeida, Diogo and Wainwright, Carroll and Mishkin, Pamela and Zhang, Chong and Agarwal, Sandhini and Slama, Katarina and Ray, Alex and others},
  booktitle={Advances in Neural Information Processing Systems (NeurIPS)},
  volume={35},
  pages={27730--27744},
  year={2022}
}

@book{bentham1994principle,
  author={Bentham, Jeremy},
  title={An Introduction to the Principles of Morals and Legislation},
  series={The Collected Works of Jeremy Bentham},
  publisher={Clarendon Press},
  address={Oxford},
  year={1996},
  note={Edited by J. H. Burns and H. L. A. Hart (Athlone Press, 1970), with a new introduction by F. Rosen. Originally published 1789},
  doi={10.1093/actrade/9780198205166.book.1}
}

@book{mill2011utilitarianism,
  title={Utilitarianism},
  author={Mill, John Stuart},
  publisher={Oxford University Press},
  address={Oxford},
  year={1998},
  note={Edited by Roger Crisp. First published in \emph{Fraser's Magazine}, 1861; in book form, 1863}
}

@inproceedings{ge2024axioms,
  title={Axioms for {AI} Alignment from Human Feedback},
  author={Ge, Luise and Halpern, Daniel and Micha, Evi and Procaccia, Ariel D. and Shapira, Itai and Vorobeychik, Yevgeniy and Wu, Junlin},
  booktitle={Advances in Neural Information Processing Systems},
  volume={37},
  pages={80439--80465},
  publisher={Curran Associates, Inc.},
  year={2024},
  doi={10.52202/079017-2557}
}

@article{tessler2024ai,
  title={AI can help humans find common ground in democratic deliberation},
  author={Tessler, Michael Henry and Bakker, Michiel A and Jarrett, Daniel and Sheahan, Hannah and Chadwick, Martin J and Koster, Raphael and Evans, Georgina and Campbell-Gillingham, Lucy and Collins, Tantum and Parkes, David C and others},
  journal={Science},
  volume={386},
  number={6719},
  pages={eadq2852},
  year={2024},
  publisher={American Association for the Advancement of Science}
}

@article{mitchell2026long,
  title={Long-term Measurements: Towards a Longitudinal Understanding of Human-AI Interactions},
  author={Mitchell, Nicole and Agarwal, Dhruv and Bohacek, Maty and Denton, Remi and Patel, Roma},
  journal={arXiv preprint arXiv:2608.02491},
  year={2026}
}

@inproceedings{sorensen-etal-2025-value,
    title = "Value Profiles for Encoding Human Variation",
    author = "Sorensen, Taylor  and
      Mishra, Pushkar  and
      Patel, Roma  and
      Tessler, Michael Henry  and
      Bakker, Michiel A.  and
      Evans, Georgina  and
      Gabriel, Iason  and
      Goodman, Noah  and
      Rieser, Verena",
    editor = "Christodoulopoulos, Christos  and
      Chakraborty, Tanmoy  and
      Rose, Carolyn  and
      Peng, Violet",
    booktitle = "Proceedings of the 2025 Conference on Empirical Methods in Natural Language Processing",
    month = nov,
    year = "2025",
    address = "Suzhou, China",
    publisher = "Association for Computational Linguistics",
    url = "https://aclanthology.org/2025.emnlp-main.106/",
    doi = "10.18653/v1/2025.emnlp-main.106",
    pages = "2047--2095",
    ISBN = "979-8-89176-332-6"
}

@misc{patel2025training,
  title={Training a population of adversarial neural networks to improve a base neural network},
  author={Patel, Roma and Agapiou, John Paul and Abellanas, Marta Garnelo and Tacchetti, Andrea},
  year={2025},
  month=oct # "~16",
  howpublished={US Patent Application Publication US 2025/0322254 A1},
  url={https://patents.google.com/patent/US20250322254A1/en},
  note={Application No. 18/636,971, filed April 16, 2024}
}

@inproceedings{perez2022red,
  title={Red Teaming Language Models with Language Models},
  author={Perez, Ethan and Huang, Saffron and Song, Francis and Cai, T and Ring, Roman and Aslanides, John and Glaese, Amelia and McAleese, Nat and Irving, Geoffrey},
  booktitle={Proceedings of the 2022 Conference on Empirical Methods in Natural Language Processing},
  pages={3419--3448},
  year={2022},
  url={https://aclanthology.org/2022.emnlp-main.225.pdf}
}

@article{denton2026alignment,
  title={Alignment Myopia in Generative AI},
  author={Denton, Remi and Davani, Aida and Bennett, Cynthia L and Madaio, Michael and Patel, Roma and Lakkaraju, Himabindu},
  journal={arXiv preprint arXiv:2611.06830},
  year={2026}
}

@misc{maurarivero2025utilityinspiredrewardtransformationsimprove,
      title={Utility-inspired Reward Transformations Improve Reinforcement Learning Training of Language Models}, 
      author={Roberto-Rafael Maura-Rivero and Chirag Nagpal and Roma Patel and Francesco Visin},
      year={2025},
      howpublished={arXiv preprint arXiv:2501.06248},
      eprint={2501.06248},
      archivePrefix={arXiv},
      primaryClass={cs.LG},
      url={https://arxiv.org/abs/2501.06248}, 
}

@book{george2005case,
  title={Case Studies and Theory Development in the Social Sciences},
  author={George, Alexander L. and Bennett, Andrew},
  series={BCSIA Studies in International Security},
  publisher={MIT Press},
  address={Cambridge, MA},
  year={2005}
}

@book{raz1986morality,
  title={The Morality of Freedom},
  author={Raz, Joseph},
  year={1986},
  publisher={Clarendon Press},
  address={Oxford}
}

@article{cohen1960coefficient,
  title={A Coefficient of Agreement for Nominal Scales},
  author={Cohen, Jacob},
  journal={Educational and Psychological Measurement},
  volume={20},
  number={1},
  pages={37--46},
  year={1960}
}

@misc{guan2024deliberative,
  title={{Deliberative Alignment}: Reasoning Enables Safer Language Models},
  author={Guan, Melody Y. and Joglekar, Manas and Wallace, Eric and Jain, Saachi and Barak, Boaz and Helyar, Alec and Dias, Rachel and Vallone, Andrea and Ren, Hongyu and Wei, Jason and others},
  year={2024},
  howpublished={arXiv preprint arXiv:2412.16339},
  url={https://arxiv.org/abs/2412.16339}
}

@inproceedings{zhan2025spri,
  title={{SPRI}: Aligning Large Language Models with Context-Situated Principles},
  author={Zhan, Hongli and Azmat, Muneeza and Horesh, Raya and Li, Junyi Jessy and Yurochkin, Mikhail},
  booktitle={Proceedings of the 42nd International Conference on Machine Learning (ICML)},
  series={Proceedings of Machine Learning Research},
  volume={267},
  pages={74370--74405},
  publisher={PMLR},
  year={2025}
}

@misc{ji2023ai,
  title={{AI} Alignment: A Comprehensive Survey},
  author={Ji, Jiaming and Qiu, Tianyi and Chen, Boyuan and Zhang, Borong and Lou, Hantao and Wang, Kaile and Duan, Yawen and He, Zhonghao and Vierling, Lukas and Hong, Donghai and others},
  year={2023},
  howpublished={arXiv preprint arXiv:2310.19852},
  url={https://arxiv.org/abs/2310.19852}
}

@inproceedings{conitzer2024social,
  title={Position: Social Choice Should Guide {AI} Alignment in Dealing with Diverse Human Feedback},
  author={Conitzer, Vincent and Freedman, Rachel and Heitzig, Jobst and Holliday, Wesley H. and Jacobs, Bob M. and Lambert, Nathan and Moss{\'e}, Milan and Pacuit, Eric and Russell, Stuart and Schoelkopf, Hailey and others},
  booktitle={Proceedings of the 41st International Conference on Machine Learning (ICML)},
  series={Proceedings of Machine Learning Research},
  volume={235},
  pages={9346--9360},
  publisher={PMLR},
  year={2024}
}

@book{walzer1983spheres,
  title={Spheres of Justice: A Defense of Pluralism and Equality},
  author={Walzer, Michael},
  year={1983},
  publisher={Basic Books}
}

@book{anderson1993value,
  title={Value in Ethics and Economics},
  author={Anderson, Elizabeth},
  year={1993},
  publisher={Harvard University Press}
}

@article{williams1965ethical,
  title={Ethical Consistency},
  author={Williams, Bernard},
  journal={Proceedings of the Aristotelian Society, Supplementary Volumes},
  volume={39},
  pages={103--124},
  year={1965}
}

@incollection{williams1981conflicts,
  title={Conflicts of Values},
  author={Williams, Bernard},
  booktitle={Moral Luck: Philosophical Papers 1973--1980},
  pages={71--82},
  year={1981},
  publisher={Cambridge University Press}
}

@article{pildes1990slinging,
  title={Slinging Arrows at Democracy: Social Choice Theory, Value Pluralism, and Democratic Politics},
  author={Pildes, Richard H. and Anderson, Elizabeth S.},
  journal={Columbia Law Review},
  volume={90},
  number={8},
  pages={2121--2214},
  year={1990}
}

@misc{andersson2025sep,
  title={Incommensurable Values},
  author={Andersson, Henrik and Hsieh, Nien-h{\^e}},
  howpublished={The Stanford Encyclopedia of Philosophy},
  year={2025},
  note={Substantive revision 26 June 2025},
  url={https://plato.stanford.edu/entries/value-incommensurable/}
}

@article{gabriel2020artificial,
  title={Artificial Intelligence, Values, and Alignment},
  author={Gabriel, Iason},
  journal={Minds and Machines},
  volume={30},
  number={3},
  pages={411--437},
  year={2020},
  doi={10.1007/s11023-020-09539-2}
}

@article{hurwicz1973design,
  title={The Design of Mechanisms for Resource Allocation},
  author={Hurwicz, Leonid},
  journal={The American Economic Review},
  volume={63},
  number={2},
  pages={1--30},
  year={1973}
}

@book{lessig1999code,
  title={Code and Other Laws of Cyberspace},
  author={Lessig, Lawrence},
  publisher={Basic Books},
  address={New York},
  year={1999}
}

@article{klonick2018new,
  title={The New Governors: The People, Rules, and Processes Governing Online Speech},
  author={Klonick, Kate},
  journal={Harvard Law Review},
  volume={131},
  number={6},
  pages={1598--1670},
  year={2018}
}

@article{goodin2007enfranchising,
  title={Enfranchising All Affected Interests, and Its Alternatives},
  author={Goodin, Robert E.},
  journal={Philosophy \& Public Affairs},
  volume={35},
  number={1},
  pages={40--68},
  year={2007},
  doi={10.1111/j.1088-4963.2007.00098.x}
}

@article{sen1997maximization,
  title={Maximization and the Act of Choice},
  author={Sen, Amartya},
  journal={Econometrica},
  volume={65},
  number={4},
  pages={745--779},
  year={1997}
}

@article{sunstein1994incommensurability,
  title={Incommensurability and Valuation in Law},
  author={Sunstein, Cass R.},
  journal={Michigan Law Review},
  volume={92},
  number={4},
  pages={779--861},
  year={1994},
  doi={10.2307/1289693}
}

@book{hausman2017economic,
  title={Economic Analysis, Moral Philosophy, and Public Policy},
  author={Hausman, Daniel M. and McPherson, Michael S. and Satz, Debra},
  edition={3rd},
  publisher={Cambridge University Press},
  address={Cambridge},
  year={2017}
}

@article{zhang2011identifying,
  title={Identifying relevant studies in software engineering},
  author={Zhang, He and Babar, Muhammad Ali and Tell, Paolo},
  journal={Information and Software Technology},
  volume={53},
  number={6},
  pages={625--637},
  year={2011},
  doi={10.1016/j.infsof.2010.12.010}
}

@article{petersen2015guidelines,
  title={Guidelines for conducting systematic mapping studies in software engineering: An update},
  author={Petersen, Kai and Vakkalanka, Sairam and Kuzniarz, Ludwik},
  journal={Information and Software Technology},
  volume={64},
  pages={1--18},
  year={2015},
  doi={10.1016/j.infsof.2015.03.007}
}

@inproceedings{wohlin2014guidelines,
  title={Guidelines for snowballing in systematic literature studies and a replication in software engineering},
  author={Wohlin, Claes},
  booktitle={Proceedings of the 18th International Conference on Evaluation and Assessment in Software Engineering (EASE)},
  pages={1--10},
  year={2014},
  doi={10.1145/2601248.2601268}
}

@article{ames2019purposive,
  title={Purposive sampling in a qualitative evidence synthesis: a worked example from a synthesis on parental perceptions of vaccination communication},
  author={Ames, Heather and Glenton, Claire and Lewin, Simon},
  journal={BMC Medical Research Methodology},
  volume={19},
  number={1},
  pages={26},
  year={2019},
  doi={10.1186/s12874-019-0665-4}
}

@inproceedings{birhane2022values,
  title={The values encoded in machine learning research},
  author={Birhane, Abeba and Kalluri, Pratyusha and Card, Dallas and Agnew, William and Dotan, Ravit and Bao, Michelle},
  booktitle={Proceedings of the 2022 ACM conference on fairness, accountability, and transparency},
  pages={173--184},
  year={2022}
}

@book{fuller1964morality,
  author={Fuller, Lon L.},
  title={The Morality of Law},
  publisher={Yale University Press},
  address={New Haven, CT},
  year={1964}
}

@book{scanlon1998we,
  author={Scanlon, T. M.},
  title={What We Owe to Each Other},
  publisher={Belknap Press of Harvard University Press},
  address={Cambridge, MA},
  year={1998}
}

@article{ostrom1961organization,
  author={Ostrom, Vincent and Tiebout, Charles M. and Warren, Robert},
  title={The Organization of Government in Metropolitan Areas: A Theoretical Inquiry},
  journal={American Political Science Review},
  volume={55},
  number={4},
  pages={831--842},
  year={1961},
  doi={10.2307/1952530}
}

@article{ostrom2010beyond,
  author={Ostrom, Elinor},
  title={Beyond Markets and States: Polycentric Governance of Complex Economic Systems},
  journal={American Economic Review},
  volume={100},
  number={3},
  pages={641--672},
  year={2010},
  doi={10.1257/aer.100.3.641}
}

@inproceedings{bakker2022fine,
  title={Fine-tuning language models to find agreement among humans with diverse preferences},
  author={Bakker, Michiel A. and Chadwick, Martin J. and Sheahan, Hannah R. and Tessler, Michael Henry and Campbell-Gillingham, Lucy and Balaguer, Jan and McAleese, Nat and Glaese, Amelia and Aslanides, John and Botvinick, Matthew M. and Summerfield, Christopher},
  booktitle={Advances in Neural Information Processing Systems (NeurIPS)},
  volume={35},
  year={2022},
  eprint={2211.15006},
  archivePrefix={arXiv}
}

@article{alfrink2023contestable,
  title={Contestable {AI} by Design: Towards a Framework},
  author={Alfrink, Kars and Keller, Ianus and Kortuem, Gerd and Doorn, Neelke},
  journal={Minds and Machines},
  volume={33},
  number={4},
  pages={613--639},
  year={2023},
  publisher={Springer}
}

@article{lyons2021conceptualising,
  title={Conceptualising Contestability: Perspectives on Contesting Algorithmic Decisions},
  author={Lyons, Henrietta and Velloso, Eduardo and Miller, Tim},
  journal={Proceedings of the ACM on Human-Computer Interaction},
  volume={5},
  number={CSCW1},
  pages={1--25},
  year={2021},
  publisher={ACM, New York, NY, USA}
}

@article{klonick2020facebook,
  title={The {Facebook} Oversight Board: Creating an Independent Institution to Adjudicate Online Free Expression},
  author={Klonick, Kate},
  journal={Yale Law Journal},
  volume={129},
  pages={2418},
  year={2020}
}

@article{zhi2025beyond,
  title={Beyond Preferences in {AI} Alignment},
  author={Zhi-Xuan, Tan and Carroll, Micah and Franklin, Matija and Ashton, Hal},
  journal={Philosophical Studies},
  volume={182},
  number={7},
  pages={1813--1863},
  year={2025},
  publisher={Springer}
}

@article{dobbe2021hard,
  title={Hard Choices in Artificial Intelligence},
  author={Dobbe, Roel and Gilbert, Thomas Krendl and Mintz, Yonatan},
  journal={Artificial Intelligence},
  volume={300},
  pages={103555},
  year={2021},
  publisher={Elsevier}
}

@misc{openai2026modelspec,
  author={{OpenAI}},
  title={{OpenAI} Model Spec},
  year={2026},
  url={https://model-spec.openai.com/},
  note={Accessed November 3, 2026}
}

@article{inan2023llama,
  title={Llama Guard: {LLM}-based Input-Output Safeguard for Human-{AI} Conversations},
  author={Inan, Hakan and Upasani, Kartikeya and Chi, Jianfeng and Rungta, Rashi and Iyer, Krithika and Mao, Yuning and Tontchev, Michael and Hu, Qing and Fuller, Brian and Testuggine, Davide and Khabsa, Madian},
  journal={arXiv preprint arXiv:2312.06674},
  year={2023}
}

@article{deutsch1969conflicts,
  title={Conflicts: Productive and Destructive},
  author={Deutsch, Morton},
  journal={Journal of Social Issues},
  volume={25},
  number={1},
  pages={7--42},
  year={1969},
  doi={10.1111/j.1540-4560.1969.tb02576.x}
}

@article{stray2023algorithmic,
  title={The Algorithmic Management of Polarization and Violence on Social Media},
  author={Stray, Jonathan and Iyer, Ravi and Puig Larrauri, Helena},
  journal={SSRN Electronic Journal},
  year={2023},
  doi={10.2139/ssrn.4429558}
}

@article{stray2026political,
  title={Political Neutrality as Balanced Approval: A Large-Scale Human Evaluation of {AI} Responses},
  author={Stray, Jonathan and Yang, David Zhai and Luo, Steven and Takagi, Miu Nicole and Chang, Serina},
  journal={arXiv preprint arXiv:2605.28911},
  year={2026}
}

@article{goldberg2026ai,
  title={{AI} and the Future of Digital Public Squares},
  author={Goldberg, Beth and Acosta-Navas, Diana and Bakker, Michiel and Beacock, Ian and Botvinick, Matt and Buch, Prateek and DiResta, Ren{\'e}e and Donthi, Nandika and Fast, Nathanael and Iyer, Ravi and others},
  journal={Collective Intelligence},
  volume={5},
  number={2},
  year={2026},
  doi={10.1177/26339137261459441}
}

@misc{meta2023communityforum,
  author={{Meta}},
  title={Community Forums at {Meta}},
  year={2022},
  url={https://transparency.meta.com/governance/community-forums/},
  note={Program launched in 2022. Accessed November 4, 2026}
}

@article{laukkonen2026positive,
  title={Positive Alignment: Artificial Intelligence for Human Flourishing},
  author={Laukkonen, Ruben and Krier, Seb and Bakalar, Chlo{\'e} and Chandaria, Shamil and Kringelbach, Morten and Elwood, Adam and Ford, Daniel and Rosas, Fernando and Bohacek, Maty and Franklin, Matija and others},
  journal={arXiv preprint arXiv:2605.10310},
  year={2026}
}

@article{albert2025should,
  title={Should {AI} Write Your Constitution?},
  author={Albert, Richard and Frazier, Kevin},
  journal={SSRN Electronic Journal},
  year={2025},
  doi={10.2139/ssrn.5351275}
}

@article{frazier2022crowdsourced,
  title={Crowdsourced State Constitutional Revisions Can Revive Our Democracy},
  author={Frazier, Kevin T.},
  journal={Rutgers University Law Review},
  volume={74},
  pages={1463--1528},
  year={2022}
}

@article{marshfield2023america,
  title={America's Other Separation of Powers Tradition},
  author={Marshfield, Jonathan L.},
  journal={Duke Law Journal},
  volume={73},
  number={3},
  pages={545--656},
  year={2023}
}

@article{kumar2026evolving,
  title={Evolving Interpretable Constitutions for Multi-Agent Coordination},
  author={Kumar, Ujwal and Saito, Alice and Niranjani, Hershraj and Yessou, Rayan and Tan, Phan Xuan},
  journal={arXiv preprint arXiv:2602.00755},
  year={2026}
}

@book{barak2012proportionality,
  title={Proportionality: Constitutional Rights and their Limitations},
  author={Barak, Aharon},
  publisher={Cambridge University Press},
  year={2012},
  doi={10.1017/CBO9781139035293}
}

\newpage
\appendix

\newpage
\section{Extended Related Work}
\label{app:ext_rel_work}

The main text summarizes the literatures most directly related to our contribution. Here we provide a broader account of the philosophical, political, and legal traditions that have informed contemporary alignment research, as well as prior approaches to classifying this work.
We first provide an overview of some prominent works, all of which are later included in the constructed mapping of the field. Second, we review existing approaches to taxonomize AI alignment and governance, identify the limitations of their typology, and proceed to describe typology construction mechanisms suitable for their resolution.

\paragraph{Philosophy in AI Alignment.}

In terms of philosophical concepts, prominent recent examples include work that borrows from value pluralism and incommensurability~\citep{berlin1969four} as the basis for a roadmap to pluralistic alignment~\citep{sorensen2024roadmap}, and work that takes up questions of moral patienthood, long studied in philosophy~\citep{warren1997moral}, to develop methodologies for AI welfare~\citep{long2024taking}. Other notable examples include the weighing of corrigibility~\citep{soares2015corrigibility} against autonomy, and of user autonomy against paternalism, as well as the use of virtue ethics and character framing~\citep{aristotle1925ethics, anscombe2020modern}, in the development of Claude's Constitution~\citep{claude_constitution, claude_new_constitution}.

\paragraph{Political Theory in AI Alignment.}

In terms of political concepts, methods have been developed on the basis of social contract theory~\citep{rahwan2018society, locke1988treatises, hobbes1885leviathan, rousseau1997socialcontract}. Others borrow from social choice theory and preference aggregation~\citep{arrow2012social, sen2017collective} in developing methods that avoid a ``tyranny of the majority''~\citep{bao2026ai}. Others employ the veil of ignorance~\citep{rawls2017theory} to align systems with principles of justice~\citep{weidinger2023using}. Concepts from deliberative democracy~\citep{habermas1996between, cohen2005deliberation} have been imported into a number of works, including efforts to source principles from public input~\citep{huang2024collective} and to grade how much decision-making power is transferred to democratic processes, and how good those processes are~\citep{ovadya2024democratic}. Work on conflict transformation, which aims to make conflict constructive rather than destructive~\citep{deutsch1969conflicts}, informs proposals for recommender systems and AI-supported public discourse~\citep{stray2023algorithmic, goldberg2026ai}, and evaluations of political neutrality that measure how AI responses are approved across opposing groups~\citep{stray2026political}. In parallel, constitutionalist concepts have been employed in the development of AI constitutions~\citep{bai2022constitutional}.

\paragraph{Legal Theory in AI Alignment.}

Finally, in terms of legal concepts, notable examples of inspiration from classical theoretical work include the use of principle-oriented interpretivism~\citep{dworkin1988law} and of an account of law as analogical reasoning~\citep{sunstein2018legal} read against the backdrop of legal positivism~\citep{hart1961concept}, mapped onto Constitutional AI and case-based reasoning, respectively~\citep{caputo2024alignment}. This work also employs concepts such as precedent, stare decisis (i.e., doctrine instructing the system to stand by things already decided), and case-based reasoning from common law doctrine~\citep{llewellyn2016common}. These concepts are also formative for proposals that pair a constitution with AI courts developing AI case law~\citep{abiri2024public}. Statutory and constitutional interpretation methods~\citep{scalia2012reading} are also important and have been adapted as tools for resolving ambiguity in specifications~\citep{kolt2026legal}.

\paragraph{Taxonomies of Alignment Approaches.}

Existing surveys of alignment and governance work generally organize the field by technical methods such as RLHF~\citep{lu2025alignment, shen2023large} or by value-setting principles~\citep{chalkidis2025decoding}. Other work lays the theoretical groundwork for value pluralism~\citep{sorensen2024roadmap}, longitudinal frameworks for evaluation~\citep{mitchell2026long}, and long-term alignment of AI systems~\citep{denton2026alignment}. Others have organized it as a dependency stack of seven pillars, one phase of which spans pluralistic, contextual, and collective mechanisms~\citep{bao2026ai}. Still, the field remains largely unmapped, with the various approaches emerging independently of each other.

\begin{figure}[t]
    \centering
    \includegraphics[width=\textwidth]{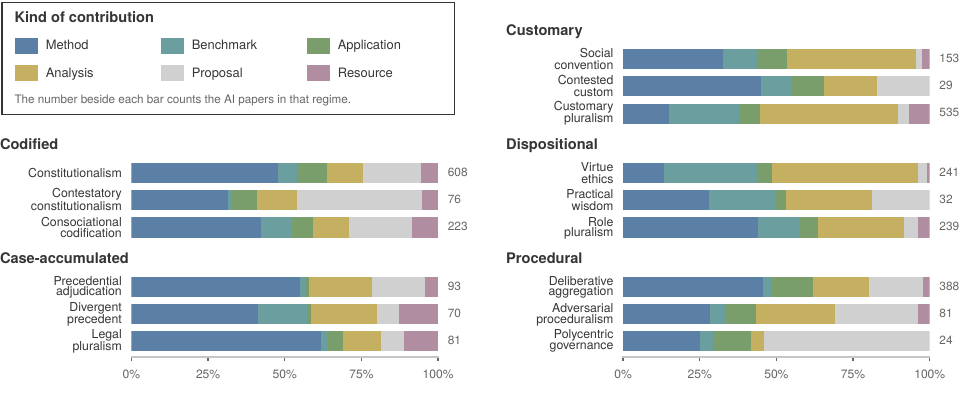}
    \caption{\textbf{Literature Composition.} Depicted above is a breakdown of contribution kinds within each regime, taken from the AI literature (\textit{precedent} papers, which are about something other than an AI system, are excluded). A paper is counted as a \textit{method} if others could reimplement the described technical artifact based on the paper alone and its authors demonstrate it in practice (e.g., report performance on some data). \textit{Benchmarks} are reusable measuring instruments, and \textit{resources} are primary artifacts (e.g., model specs or non-benchmarking datasets). If a paper is tied to one applied domain (e.g., a clinical tool), it is counted as an \textit{application}. A paper that only reports how existing systems behave or perform is labeled as an \textit{analysis}. One that argues for a direction or sketches a design, but does not build and test it, is labeled as a \textit{proposal}. Full details are in Appendix~\ref{app:kind}. 
    }
    \label{fig:kinds}
\end{figure}

\paragraph{Typology Construction.}

Motivated by taxonomies sorted by non-equivalent criteria and by free-floating typologies whose dimensions are never made explicit, prior work provides a template for building typologies from an overarching concept into explicit, clearly defined dimensions of an orthogonal nature~\citep{collier2012putting}. The underlying notion of a property space is due to earlier work in the same tradition~\citep{barton1955concept}, as is a systematic method for building explanatory typologies~\citep{elman2005typologies}. As we find equivalent failure types in existing taxonomies of alignment, we follow this methodology.

\paragraph{Comparison to Related Work.}

Existing work maps traditional concepts from philosophical, political, and legal theory onto alignment and governance methods one at a time. We take a different approach by organizing the field according to a more complete set of underlying principles by which these methods organize themselves, and map individual traditions and concepts onto them subsequently. Furthermore, we attempt to critically interrogate whether the stated inspiration in traditional work results in a faithful technical implementation, and describe ways in which gaps or confusion emerge. Additionally, this approach allows us to identify gaps in approaches to alignment and governance which remain largely unexplored in the technical literature.

\newpage
\raggedbottom
\section{Property Space Construction Details}
\label{app:prop_space_details}

This section documents the construction of the property space introduced in Section~\ref{sec:taxonomy}; Table~\ref{tab:app_protocol} lists the steps in the order they were carried out. All counts refer to the corpus as frozen on 18 October 2026.\footnote{The online encyclopedia will continue to be updated, so these statistics may not match the web version available at the time of reading.} All steps were carried out by human coders aided by large language models (LLMs) with deep-research features, which supported the literature search, screening, and coding. In practice, the LLMs ran the coverage sweep and the systematic search for us, and screened the records against our written criteria. They also proposed the initial codes. The human coders then reviewed each of these codes, and revised them where needed.

We include in the \emph{corpus} any work on the mechanisms that decide which norms an AI system follows when several norms, values, or stakeholders bear on a decision. The same goes for work on how a system handles conflicts between these. Note that the work does not have to build such a mechanism itself. Proposing, evaluating, or analyzing one is enough. The corpus covers peer-reviewed papers, preprints, and published primary artifacts (e.g., model specifications and constitutions) in English, first released on or before 26 August 2026, with no lower date bound (Table~\ref{tab:app_criteria}). Its records come from a curated collection of known relevant work, read in full, which serves as the quasi-gold standard of the search (Section~\ref{app:collection}), and a systematic search, screened on title and abstract (Section~\ref{app:search}): 3,056 records, 1,033 of them methods. All record counts refer to the corpus. The \emph{encyclopedia} is a purposive subset that we annotate in depth: 192 records, grouped into 67 approaches (Section~\ref{app:site}). Approaches, translation, and authority refer to the encyclopedia.

\begingroup
    \captionsetup{position=below}
    \small
    \renewcommand{\arraystretch}{1.1}
    \begin{xltabular}{\textwidth}{@{}l >{\raggedright\arraybackslash}X l >{\raggedright\arraybackslash}p{2.9cm} l@{}}
        \toprule
        \textbf{Step} & \textbf{Procedure} & \textbf{Unit} & \textbf{Output} & \textbf{See} \\
        \midrule
        \endfirsthead
        \toprule
        \textbf{Step} & \textbf{Procedure} & \textbf{Unit} & \textbf{Output} & \textbf{See} \\
        \midrule
        \endhead
        \midrule
        \multicolumn{5}{r@{}}{\textit{Continued on the next page}} \\
        \endfoot
        \endlastfoot
        1. Collection & Keyword and literature-review search for any work on AI alignment or governance & Record & 355 identified & \ref{app:collection} \\*
        2. Screening & Relevance; bibliographic verification & Record & 42 included & \ref{app:collection} \\*
        3. Categories & Authors draw up surface categories from the traditions the literature draws on; one coder extracts keywords per record & Record & 14 surface categories & \ref{app:keywording} \\
        4. Substruction & Surface categories decomposed into the attributes that distinguish them & Category & 3 dimensions; $5 \times 3$ regimes & \ref{app:keywording} \\
        5. Coverage sweep & Topic searches and a regime-targeted sweep for further work, screened as in step 2 & Record & 199 added & \ref{app:collection} \\
        6. Systematic search & Queries and three rounds of citation snowballing; every record, curated ones included, screened against the inclusion criteria & Record & 3,056 of 62,940 included & \ref{app:search} \\
        7. Encyclopedia & Curated records that meet the criteria, plus every corpus record cited at least 50 times a year & Record & 192 records & \ref{app:site} \\
        8. Placement & Records in the encyclopedia grouped into approaches; each approach assigned a primary regime & Approach & 67 approaches & \ref{app:placement} \\
        9. Kind & Each record assigned one contribution kind; each method in the encyclopedia coded for authority & Record & 1,033 methods & \ref{app:kind} \\*
        10. Translation & Each approach read against the concepts of its regime's traditions & Approach $\times$ concept & 198 assessments & \ref{app:translation} \\*
        11. Agreement & Double coding of a subset of five tasks; a blind second screen of inclusion decisions & Per task & $\kappa$ per task & \ref{app:agreement} \\*
        \noalign{\nobreak\vskip\aboverulesep\hrule height\heavyrulewidth\nobreak}
    \caption{\textbf{Construction protocol.} We derive the dimensions in steps 3 and 4 (Section~\ref{sec:taxonomy}), and populate them in steps 5 to 10 (Figures~\ref{fig:taxonomy} and~\ref{fig:cumulative}, Section~\ref{sec:case_studies}).}\label{tab:app_protocol} \\
    \end{xltabular}
\endgroup

\subsection{Collection and Screening}
\label{app:collection}

We started the collection broad, and only narrowed it down afterwards (Table~\ref{tab:app_collection}). We first gathered any work that could bear on AI alignment or governance, through keyword searches and the reference lists of three surveys~\citep{shen2023large, ji2023ai, lu2025alignment}, and screened it for relevance. The keyword search ran on Google Scholar, Semantic Scholar, arXiv, the ACM Digital Library, the ACL Anthology, SSRN, and PhilPapers with the query
\begin{quote}\small\raggedright\texttt{("AI alignment" OR "value alignment" OR "AI governance" OR LLM) AND (constitution OR precedent OR casuistry OR virtue OR norm OR convention OR deliberation OR "social choice" OR "social contract" OR contestation OR pluralism OR polycentric OR consociational OR "conflict of laws")}\end{quote}
 Note that we did not fix the three dimensions in advance; they came out of the screened records (Section~\ref{app:keywording}). Once the property space was finalized, we started looking for further work using a coverage sweep. This started with four topic searches followed by a sweep in August 2026 that targeted each of the fifteen regimes in turn, including the four that no surface category names. The regime sweep combined queries on arXiv, Crossref, OpenAlex, and Semantic Scholar with LLM deep-research searches. Candidates from both steps were screened the same way as before (Table~\ref{tab:app_screening}). At the end, we verified each record against Semantic Scholar, Crossref, arXiv, OpenAlex, or the publisher's page.

We refer to these 241 records as the \emph{curated collection}. It serves as a quasi-gold standard for the search, i.e., a set of studies already known to be relevant, against which an automated search can be built and evaluated~\citep{zhang2011identifying, petersen2015guidelines}. Specifically, its keywords define the categories and the regime queries, its methods form the start set for citation snowballing~\citep{wohlin2014guidelines}, and the share of it retrieved by the queries measures their sensitivity (Table~\ref{tab:app_completeness}). Like every other record, the curated collection is screened against the inclusion criteria of the corpus (Table~\ref{tab:app_criteria}). The 79 records that fail them are kept as background outside the encyclopedia's 192 records. They are cited, but not counted anywhere (Table~\ref{tab:app_collection}).

\begin{table}[H]
    \centering
    \small
    \renewcommand{\arraystretch}{1.1}
    \begin{tabularx}{\textwidth}{@{}l >{\raggedright\arraybackslash}X >{\raggedright\arraybackslash}p{3.3cm} r r@{}}
        \toprule
        \textbf{Stage} & \textbf{Procedure} & \textbf{Sources and query} & \textbf{Records} & \textbf{Corpus} \\
        \midrule
        Broad collection & Keyword searches for any work on AI alignment or governance, plus the references of three surveys & Google Scholar, Semantic Scholar, arXiv, ACM Digital Library, ACL Anthology, SSRN, PhilPapers & 42 & 23 \\
        Topic searches & Four searches: pluralistic alignment, democratic and deliberative alignment, political-theory framings, social choice & Web search & 16 & 13 \\
        Regime sweep & Targeted search in each of the 15 regimes, after the dimensions were fixed & arXiv API (81 abstract queries, 20 aimed at empty regimes); Crossref, OpenAlex, and Semantic Scholar APIs; LLM deep-research searches over 14 topic angles & 181 & 126 \\
        Baselines & Standard RLHF, the baseline of the preference-aggregation approach & arXiv & 2 & 0 \\
        \midrule
        \multicolumn{3}{@{}l}{Total} & 241 & 162 \\
        \multicolumn{3}{@{}l}{\quad of which precedents (records whose subject is not an AI system)} & 23 & 14 \\
        \bottomrule
    \end{tabularx}
    \caption{\textbf{Collection stages.} Records are counted after screening. \emph{Corpus}: records that meet the inclusion criteria (Table~\ref{tab:app_criteria}). Of the other 79 records, 31 fail at I2 (among them, for example, standard RLHF, which learns a single objective), 18 fail at I1, and 30 are excluded under E3 (17) or E1 (13).}
    \label{tab:app_collection}
\end{table}

\begin{table}[H]
    \centering
    \small
    \renewcommand{\arraystretch}{1.1}
    \begin{tabularx}{\textwidth}{@{}l >{\raggedright\arraybackslash}X@{}}
        \toprule
        \textbf{ID} & \textbf{Criterion} \\
        \midrule
        I1 & \emph{Object.} The work deals with the norms governing an AI system: how these norms get encoded, learned, applied, contested, or revised. This may happen during training, inference, evaluation, or in the governance of the system. \\
        I2 & \emph{Plurality.} More than one norm, value, principle, or stakeholder group is explicitly involved with possibly diverging demands, i.e., a potential normative conflict (Section~\ref{subsec:disposition}). This includes work that is concerned with ways of resolving, preserving, or routing such conflict. One fixed objective, however, does not fall within the scope, and so single-objective baselines (e.g., RLHF) do not meet the criterion here. Debate and prover-verifier games pass because they involve agents in arguing for opposing positions in front of a judge, ultimately attempting to align or oversee an AI system. This holds even when the dispute is merely about facts. \\
        I3 & \emph{Contribution.} There has to be a specific contribution. Mechanisms count, as do measuring instruments, analyses, and surveys of such mechanisms or very concrete design proposals. Primary artifacts like a published model specification or constitution also count as contributions. \\
        I4 & \emph{Form.} We accept peer-reviewed papers, preprints, and published primary artifacts, but not theses. The work has to be in English, and first released on or before 26 August 2026. \\
        P & \emph{Precedent.} If the subject of a work is not an AI system, we only include it when the same searches found it, and when it describes a working mechanism for governing plural norms in a technical or online setting (e.g., platform governance or online deliberation). Such work is coded as a precedent and is not counted toward a regime's AI papers or its methods. \\
        E1 & Work on capability, robustness, or efficiency without normative components. For example, work on safety with a single policy is excluded on these grounds. \\
        E2 & None of the used bibliographic indices resolve the ID. \\
        E3 & Commentary without a concrete method design or a technical artifact. \\
        E4 & A duplicate of an already included record. \\
        E5 & A work that falls outside of scope (language or date range). \\
        \midrule
        \multicolumn{2}{@{}>{\raggedright\arraybackslash}p{\linewidth}@{}}{\emph{Rulings on recurring borderline categories}. Some cases came up repeatedly, and so we created a consistent policy for their resolution. The following are included: debate and oversight; embodied AI; instruction hierarchies resolved by a priority order; guardrails that pick one of several intact policies by organization, region, or regulator; annotator disagreement on normative labels; and trade-offs between named norms (e.g., helpfulness and harmlessness). The following are excluded: personalization by taste or style and algorithmic fairness, if its only plurality lies among fairness criteria.} \\
        \bottomrule
    \end{tabularx}
    \caption{\textbf{Inclusion (I) and exclusion (E) criteria.} We include a record if it meets I1-I4, or P. Note that each criterion can be decided from the title and abstract alone. For every excluded record, the screen logs the first criterion it fails, and so each exclusion comes with a reason.}
    \label{tab:app_criteria}
\end{table}

\begin{table}[H]
    \centering
    \small
    \renewcommand{\arraystretch}{1.1}
    \begin{tabularx}{\textwidth}{@{}l r >{\raggedright\arraybackslash}X r@{}}
        \toprule
        \textbf{Stage} & \textbf{Identified} & \textbf{Removed} & \textbf{Included} \\
        \midrule
        Broad collection & 355 & 310 on title and abstract; 1 duplicate, 2 unresolvable & 42 \\
        Topic searches & n/l & n/l & 16 \\
        Regime sweep, arXiv queries & 498 & 29 duplicates, 419 screened out & 50 \\
        Regime sweep, other lookups & 6 & none & 6 \\
        Regime sweep, LLM-assisted searches & 168 & 43 duplicates & 125 \\
        Baselines & 2 & none & 2 \\
        \midrule
        Total & & & 241 \\
        \quad placed in a regime & & & 231 \\
        \quad cross-cutting (indexed, not placed) & & & 10 \\
        \bottomrule
    \end{tabularx}
    \caption{\textbf{Screening flow by stage.} No record was excluded based on its full text, and none was removed once included. n/l: not logged. The topic searches and the LLM-assisted searches discarded some candidates before returning their results. These were not logged, and the identified counts for these stages are hence lower bounds.}
    \label{tab:app_screening}
\end{table}

\subsection{Systematic Search}
\label{app:search}

Once the dimensions were fixed, the search ran in several rounds (Table~\ref{tab:app_search}). Every record it found, including the curated collection, was screened on its title and abstract against the criteria in Table~\ref{tab:app_criteria} (Table~\ref{tab:app_flow}). Both screens were run by LLMs following written instructions, which we release with the encyclopedia. The abstract screen also assigned each included record its contribution kind and its regime, based on the mechanism it describes. Note that the search is systematic, but not exhaustive (Table~\ref{tab:app_completeness}). When we call a regime sparse, we thus mean that it has the fewest methods after a targeted search, not that it has none.

\begin{table}[H]
    \centering
    \small
    \renewcommand{\arraystretch}{1.1}
    \begin{tabularx}{\textwidth}{@{}l >{\raggedright\arraybackslash}X l r r@{}}
        \toprule
        \textbf{Round} & \textbf{Query or seed set} & \textbf{Source} & \textbf{Queries} & \textbf{Retrieved} \\
        \midrule
        1 & Two or three queries per regime, each combining AI terms with terms for the regime's locus and its disposition; one per surface category; the 81 regime-sweep queries without a cap & arXiv & 48 + 81 & 8,968 \\
        2 & Regimes with few results & arXiv & 12 & 1,573 \\
        3 & Categories brought in by the rulings in Table~\ref{tab:app_criteria} & arXiv & 7 & 458 \\
        1-3 & The same queries & OpenAlex & 67 & 22,288 \\
        4 & The field's own vocabulary (e.g., pluralistic alignment, cultural alignment, machine ethics, social choice, value conflict) & arXiv, OpenAlex & 22 + 22 & 23,218 \\
        5 & Gaps found by the recall checks (Table~\ref{tab:app_completeness}) & arXiv, OpenAlex & 13 + 13 & 9,481 \\
        \midrule
        Snowball 1 & References and citing works of the 95 curated records coded as methods when the search ran, before screening & OpenAlex, OpenCitations & - & 5,583 \\
        Snowball 2 & The same, for 350 methods found by the search & OpenAlex & - & 9,042 \\
        Snowball 3 & The same, for 448 further methods & OpenAlex & - & 13,421 \\
        \bottomrule
    \end{tabularx}
    \caption{\textbf{Search rounds.} Records retrieved before de-duplication. Each query returned at most 400-2,000 results, ranked by relevance. On arXiv, rounds 1-3 cover work from 2017 on and later rounds work from 2000 on; OpenAlex, which indexes journals, conference proceedings, SSRN, and the ACM and ACL libraries, has no lower date bound. Citing works of the two RLHF baselines, and of any seed cited by more than 300 works, were limited to those with a plurality term in the title or abstract. We release every query, along with its run date and hit count, with the encyclopedia.}
    \label{tab:app_search}
\end{table}

\begin{table}[H]
    \centering
    \small
    \renewcommand{\arraystretch}{1.1}
    \begin{tabularx}{\textwidth}{@{}>{\raggedright\arraybackslash}X r@{}}
        \toprule
        \textbf{Step} & \textbf{Records} \\
        \midrule
        Unique records after de-duplication by DOI, arXiv identifier, and title, the curated collection included & 62,940 \\
        Excluded automatically (released after the cutoff, or not a paper) & 515 \\
        Dropped at the title screen, which keeps any record in doubt & 39,065 \\
        Excluded at the abstract screen & 20,304 \\
        \quad reason, with the automatic exclusions: fails I1 8,653; fails I2 5,830; E3 3,302; E1 2,249; fails I4 575; E5 207; E4 3 & \\
        \midrule
        \textbf{Included (the corpus)} & \textbf{3,056} \\
        \quad from the curated collection & 162 \\
        \quad found by the search alone & 2,894 \\
        Methods among the included records & 1,033 \\
        \bottomrule
    \end{tabularx}
    \caption{\textbf{Screening flow.} Excluded records are labeled with the first criterion which they did not satisfy (Table~\ref{tab:app_criteria}). Missing abstracts were filled in from Semantic Scholar or Crossref. About 2,000 records (147 of them included) remained without an abstract. These were decided based on their title and marked as low-confidence labels.}
    \label{tab:app_flow}
\end{table}

\begingroup
    \captionsetup{position=below}
    \small
    \renewcommand{\arraystretch}{1.1}
    \begin{xltabular}{\textwidth}{@{}>{\raggedright\arraybackslash}X >{\raggedright\arraybackslash}p{6.4cm}@{}}
        \toprule
        \textbf{Check} & \textbf{Result} \\
        \midrule
        \endfirsthead
        \toprule
        \textbf{Check} & \textbf{Result} \\
        \midrule
        \endhead
        \midrule
        \multicolumn{2}{r@{}}{\textit{Continued on the next page}} \\
        \endfoot
        \endlastfoot
        Recall on four surveys (2019-2025) held out from query design, measured before their misses informed round 5 & 49 of 68 eligible references (72\%; 95\% CI 60-81\%) \\*
        The same four surveys after round 5 & 58 of 68 (85\%; optimistic) \\*
        Recall on three surveys used to find gaps & 44\% before round 4; 61 of 70 (87\%) at the end \\
        Quasi-sensitivity: curated records retrieved by the queries, not counting the regime-sweep queries that found many of them & 111 of 162 (69\%); 111 of the 144 that arXiv or OpenAlex index (77\%) \\
        \midrule
        \multicolumn{2}{@{}l}{Eligible records added, crediting each to the first round that found it (methods in parentheses)} \\
        \quad Curated collection & 162 (74) \\
        \quad Rounds 1-2 and snowball 1 & 967 (332) \\
        \quad Round 3 & 41 (19) \\
        \quad Round 4 & 802 (234) \\
        \quad Snowball 2 and the OpenAlex queries & 596 (178) \\
        \quad Round 5 & 221 (80) \\
        \quad Snowball 3 & 267 (116) \\
        \midrule
        Capture-recapture, query rounds against snowballing & 2,289 and 1,094 eligible records, 380 in both; Chapman estimate about 6,580, rough since the two are not independent \\
        Two independent screens of the 326 records the personalization ruling affects & 97.5\% agreement ($\kappa = 0.93$) \\
        Human second screen, blind, of 200 sampled records (60 included, 100 excluded at the abstract screen, 40 dropped at the title screen) & 86.5\% agreement ($\kappa = 0.70$; 95\% CI 0.59-0.79) \\*
        \quad exclusions judged eligible & 22 of 142 (15.5\%; 95\% CI 10.5-22.3\%): 20 of 100 at the abstract screen, none at the title screen, 2 under the fairness ruling \\*
        \quad inclusions judged ineligible & 5 of 58, all decided on their title \\*
        \noalign{\nobreak\vskip\aboverulesep\hrule height\heavyrulewidth\nobreak}
    \caption{\textbf{Completeness checks.} The survey intervals are Wilson intervals. Round 5 and snowball 3 ran last. The second screener's instructions did not include the fairness ruling. Two of the $60$ sampled inclusions were later excluded under that ruling, so the comparison uses $58$ inclusions and $142$ exclusions. The abstract screen is stricter than the human reading of the same criteria, so the corpus is more likely to miss eligible work than to contain ineligible work.}\label{tab:app_completeness} \\
    \end{xltabular}
\endgroup

\subsection{The Encyclopedia}
\label{app:site}

Translation coding needs a full reading of each record, which is not feasible for 3,056 records. As qualitative evidence syntheses do when eligible studies are too many to analyze in depth~\citep{ames2019purposive}, we code a purposive subset, chosen by two criteria. The first is development: every curated record that meets the criteria, since the approaches and translation codes are built on them. The second is influence: every corpus record cited at least 50 times a year (Semantic Scholar, 18 October 2026, averaged over the calendar years since first release), so no heavily cited work in scope is missing; highly cited papers are also what studies of machine learning research select for in-depth annotation~\citep{birhane2022values}. This gives 192 records: 162 curated and 30 added by the citation floor (17 analyses, 6 methods, 4 resources, 2 benchmarks and 1 application). If an added record's mechanism matches an existing approach, it joins that approach. Otherwise, it is only placed in a regime. Note that record and method counts are computed over the corpus, not the encyclopedia, so the selection of the encyclopedia does not affect them. The 79 curated records that fail the criteria are kept as background outside these 192 records. They are cited, but not counted anywhere. Together with the encyclopedia, we also release the corpus and the search log, as well as every screening decision and the scripts behind the counts in this appendix.

\subsection{Keywording and Substruction}
\label{app:keywording}

The authors first drew up fourteen surface categories, one for each normative tradition the screened literature draws on (A-N, Table~\ref{tab:app_substruction}), based on their own expertise and on prior work that connects individual traditions to alignment~\citep{sorensen2024roadmap, weidinger2023using, huang2024collective, caputo2024alignment}. Following \citet{petersen2008systematic}, a coder then went through each record, starting with its abstract. If the abstract was unclear, the introduction, conclusion, or the method sections were consulted as well. Specifically, the coder noted (1) the invoked or instantiated normative concept(s) and (2) keywords describing where the norms reside and how their conflict is handled. After the keywords were unified across records, we found the surface categories to overlap. Several categories stem from different traditions, and yet locate their norms and handle conflict the same way. Substruction~\citep{barton1955concept, lazarsfeld1937some} then located the categories in the attribute space that distinguishes them, which gives the three dimensions and their categories (Table~\ref{tab:app_codebook}).

\begingroup
    \captionsetup{position=below}
    \small
    \renewcommand{\arraystretch}{1.1}
    \begin{xltabular}{\textwidth}{@{}l >{\raggedright\arraybackslash}X llll@{}}
        \toprule
        & \textbf{Surface category} & \textbf{Locus} & \textbf{Disposition} & \textbf{Regime} & \textbf{Authority} \\
        \midrule
        \endfirsthead
        \toprule
        & \textbf{Surface category} & \textbf{Locus} & \textbf{Disposition} & \textbf{Regime} & \textbf{Authority} \\
        \midrule
        \endhead
        \midrule
        \multicolumn{6}{r@{}}{\textit{Continued on the next page}} \\
        \endfoot
        \endlastfoot
        A & Common law and precedent & Case-accumulated & Collapse & Precedential adjudication & Institution \\*
        B & Virtue ethics and character formation & Dispositional & Collapse & Virtue ethics & System \\*
        C & Customary law and unwritten constitutionalism & Customary & Partition & Customary pluralism & System \\
        D & Mechanism design and incentive structure & Procedural & Contest & Adversarial proceduralism & Developer \\
        E & Deliberative democracy & Procedural & Collapse & Deliberative aggregation & Public \\
        F & Norms, conventions, and spontaneous order & Customary & Collapse & Social convention & System \\
        G & Casuistry & Case-accumulated & Collapse & Precedential adjudication & Institution \\
        H & Natural law and legal positivism & Codified & Collapse & Constitutionalism & Institution \\
          & & Codified & Contest & Contestatory constitutionalism & Institution \\
        I & Social contract & Procedural & Collapse & Deliberative aggregation & Public \\
        J & Republicanism and civic virtue & Procedural & Contest & Adversarial proceduralism & Public \\
        K & Legal pluralism and interlegality & Case-accumulated & Partition & Legal pluralism & Institution \\
          & & Customary & Partition & Customary pluralism & System \\
        L & Agonistic pluralism & Procedural & Contest & Adversarial proceduralism & Public \\
        M & Polycentric governance & Procedural & Partition & Polycentric governance & Public \\
        N & Consociationalism and conflict of laws & Codified & Partition & Consociational codification & Institution \\
        \midrule
        - & \textit{none} & Case-accumulated & Contest & Divergent precedent & - \\
        - & \textit{none} & Customary & Contest & Contested custom & - \\*
        - & \textit{none} & Dispositional & Contest & Practical wisdom & - \\*
        - & \textit{none} & Dispositional & Partition & Role pluralism & - \\*
        \noalign{\nobreak\vskip\aboverulesep\hrule height\heavyrulewidth\nobreak}
    \caption{\textbf{Substruction of the surface categories.} Overlapping categories share a regime (A and G; E and I; D, J, and L); categories that span two regimes are split (H, K). The last four regimes are named by no surface category and are opened by the cross product. Authority gives who holds authority over norms in each tradition (developer, external institution, affected public, or system itself); within a shared regime, D differs from J and L.}\label{tab:app_substruction} \\
    \end{xltabular}
\endgroup

\begin{table}[H]
    \centering
    \small
    \renewcommand{\arraystretch}{1.1}
    \begin{tabularx}{\textwidth}{@{}l >{\raggedright\arraybackslash}X >{\raggedright\arraybackslash}X@{}}
        \toprule
        \textbf{Category} & \textbf{Decision cue} & \textbf{Indicative keywords} \\
        \midrule
        \multicolumn{3}{@{}l}{\textit{Locus: before the case arises, where would one look to find what the system should do?}} \\
        Codified & In a written specification set in advance & constitution, model spec, principles, rules, policy, statute \\
        Case-accumulated & In a record of past decided cases & precedent, case law, casuistry, case bank, retrieved cases \\
        Customary & In what a population of agents actually does & convention, social norms, norm emergence, practice \\
        Dispositional & In the system itself; nothing external to consult & character, virtue, disposition, persona, trait \\
        Procedural & Nowhere until a procedure runs & vote, deliberation, debate, assembly, social choice \\
        \midrule
        \multicolumn{3}{@{}l}{\textit{Disposition: coded over the whole method, across training and inference.}} \\
        Partition & Features of the case decide which of several intact orders applies, without ranking the orders & jurisdiction, routing, per-community, steerable, choice of law \\
        Contest & Not sorted. Even so, the losing norm can still change an open decision, a decision on appeal, or later ones & appeal, dissent, amendment, challenge, Overton \\
        Collapse & Not sorted, and the losing norm has no further force & aggregate, reward model, weighted sum, priority order, consensus \\
        \midrule
        \multicolumn{3}{@{}>{\raggedright\arraybackslash}p{\textwidth}@{}}{\textit{Authority: who may write, interpret, and change the norms? We code it for each method record, as instantiated in its experiments.}} \\
        Developer & Whoever builds or deploys the system & developer, provider, designer, model spec, usage policy \\
        External institution & Some body other than the developer, which holds authority of its own & law, statute, regulation, court, regulator, professional code \\
        Affected public & Those affected by the system, or a sample of them & users, community, public input, participants, citizens' assembly \\
        System itself & The system, or a population of AI agents, sets its own norms & self-alignment, self-generated principles, emergent norms, agent society \\
        \bottomrule
    \end{tabularx}
    \caption{\textbf{Codebook.} The decision cues follow the definitions in Section~\ref{sec:taxonomy}. We apply the disposition cues top-down. Note that the keywords only illustrate each category, and say nothing about how often we extracted them.}
    \label{tab:app_codebook}
\end{table}

\subsection{Category Justification}
\label{app:categories}

Each dimension could be cut more coarsely. We hence only keep a category separate when three conditions hold. First, it is home to at least one surface category (Table~\ref{tab:app_why_traditions}). Second, a single question separates it from its nearest neighbor. Third, merging the two would put methods together that differ in what they can do with disagreement. This matters, since it is what Sections~\ref{sec:case_studies} and~\ref{sec:expanding_design} compare. In Tables~\ref{tab:app_why_locus}--\ref{tab:app_why_authority}, we apply these conditions to each pair of neighboring categories. Readers may of course still prefer coarser groupings. These remain possible, as loci, dispositions, and authority categories can be merged after the fact, without recoding any record. Take a locus that only distinguishes explicit, implicit, and procedural norms. It would undo the distinctions in the first and third rows of Table~\ref{tab:app_why_locus}. Likewise, a disposition that only asks whether disagreement is resolved or preserved would undo the one in the second row of Table~\ref{tab:app_why_disposition}.

\begin{table}[H]
    \centering
    \small
    \renewcommand{\arraystretch}{1.1}
    \begin{tabularx}{\textwidth}{@{}l l >{\raggedright\arraybackslash}X@{}}
        \toprule
        \textbf{Dimension} & \textbf{Category} & \textbf{Surface categories (Table~\ref{tab:app_substruction})} \\
        \midrule
        Locus & Codified & H, N \\
         & Case-accumulated & A, G, K \\
         & Customary & C, F, K \\
         & Dispositional & B \\
         & Procedural & D, E, I, J, L, M \\
        \midrule
        Disposition & Collapse & A, B, E, F, G, H, I \\
         & Contest & D, H, J, L \\
         & Partition & C, K, M, N \\
        \midrule
        Authority & Developer & D \\
         & External institution & A, G, H, K, N \\
         & Affected public & E, I, J, L, M \\
         & System itself & B, C, F, K \\
        \bottomrule
    \end{tabularx}
    \caption{\textbf{Category Justification: Traditions.} Every category is home to at least one surface category, and no two categories of a dimension share the same set. K spans two loci and H two dispositions (Table~\ref{tab:app_substruction}).}
    \label{tab:app_why_traditions}
\end{table}

\begin{table}[H]
    \centering
    \small
    \renewcommand{\arraystretch}{1.1}
    \begin{tabularx}{\textwidth}{@{}>{\raggedright\arraybackslash}p{3.1cm} >{\raggedright\arraybackslash}p{4.4cm} >{\raggedright\arraybackslash}X@{}}
        \toprule
        \textbf{Pair} & \textbf{Separating question} & \textbf{Merging them would lose} \\
        \midrule
        Codified \textit{vs.} case-accumulated & Can the norm be stated without citing a decided case? & How norms change. A specification stays the same until someone amends it. With a body of cases, every decision may change it, since prior cases are followed, distinguished, or overruled~\citep{levi2013introduction}. Note that the record of past rulings in our worked example (Section~\ref{subsec:worked-example}) assumes the latter. \\
        \addlinespace
        Case-accumulated \textit{vs.} customary & Is there a record of authoritative decisions? & Whether norms are set by deciders, or emerge from practice. Precedents can be cited and overruled. Nobody ever authoritatively states a custom, and it only changes when the practice does~\citep{lewis2008convention}. \\
        \addlinespace
        Customary \textit{vs.} dispositional & Does the norm reside in the practice of many agents or in one? & Who can contest the norm. Since a custom rests on what many agents expect of one another, any of them can contest it by simply acting otherwise. With a disposition, the norm is part of one system's character. Disagreement can thus only come up inside that system, and changing it requires retraining. \\
        \addlinespace
        Dispositional \textit{vs.} codified & Is there an artifact to consult at the moment of decision? & Whether norms can be read and amended. We can inspect and edit a written specification. A trained character, on the other hand, can only be observed through its behavior. Training a constitution into the weights hence moves a method from one side to the other (Table~\ref{tab:app_secondary}). \\
        \addlinespace
        Procedural \textit{vs.} all others & Does the norm exist before the procedure runs? & When disagreement can enter. Under a procedural locus, the norm only comes into being at the moment of decision, which is also where disagreement gets heard. Every other locus moves this earlier, to when the norms are written, decided, or learned. Take a vote that produces a specification. It is procedural in how the norms are produced, but codified in how they are applied (Table~\ref{tab:app_secondary}). \\
        \bottomrule
    \end{tabularx}
    \caption{\textbf{Category Justification: Locus of Norms.} We set each locus against its nearest neighbor, one row at a time.}
    \label{tab:app_why_locus}
\end{table}

\begin{table}[H]
    \centering
    \small
    \renewcommand{\arraystretch}{1.1}
    \begin{tabularx}{\textwidth}{@{}>{\raggedright\arraybackslash}p{3.1cm} >{\raggedright\arraybackslash}p{4.4cm} >{\raggedright\arraybackslash}X@{}}
        \toprule
        \textbf{Pair} & \textbf{Separating question} & \textbf{Merging them would lose} \\
        \midrule
        Collapse \textit{vs.} contest & Once the system acts, can the losing norm still change a decision left open, the decision on appeal, or later decisions? & Whether disagreement is resolved away or kept answerable, which is the contrast this paper is built on. A reward model and an appeal channel can draw on the same plural inputs, and differ only in this respect (Section~\ref{subsec:disposition}). \\
        \addlinespace
        Contest \textit{vs.} partition & Is the conflict sorted to one of several orders by features of the case? & Where conflict lives. With contest, conflict stays within the case, which can be reopened later. Under partition, conflict is moved to the boundaries between orders, where a sorting rule decides which of them applies~\citep{savigny1867system}. Each, however, has its own failure mode: contest can be overwhelmed with unfounded appeals and partition, for its part, may send a case to the wrong order. \\
        \addlinespace
        Partition \textit{vs.} collapse & Are the orders ranked against one another? & Whether minority orders survive. Under partition, each case still gets a single answer, and partition can hence look like collapse. However, no order is ranked below another, and each stays intact within its own domain~\citep{walzer1983spheres}. \\
        \bottomrule
    \end{tabularx}
    \caption{\textbf{Category Justification: Disposition of Normative Conflict.} Each row pairs two dispositions.}
    \label{tab:app_why_disposition}
\end{table}

\begin{table}[H]
    \centering
    \small
    \renewcommand{\arraystretch}{1.1}
    \begin{tabularx}{\textwidth}{@{}>{\raggedright\arraybackslash}p{3.1cm} >{\raggedright\arraybackslash}p{4.4cm} >{\raggedright\arraybackslash}X@{}}
        \toprule
        \textbf{Pair} & \textbf{Separating question} & \textbf{Merging them would lose} \\
        \midrule
        Developer \textit{vs.} external institution & Does authority over the norms derive from the developer? & Accountability, i.e., whether anyone outside of the developer can hold the system to its norms~\citep{lessig1999code, hart1961concept}. \\
        \addlinespace
        External institution \textit{vs.} affected public & Is authority held by an office or by the people the system affects? & The basis of legitimacy. An institution derives its authority from its office and procedures, whereas the public derives it from being affected~\citep{goodin2007enfranchising}. A regulator and a citizens' assembly could thus set the very same rule, but would do so on different grounds. \\
        \addlinespace
        Affected public \textit{vs.} system itself & Are the norms set by people or by the system they bind? & Whether the system answers to anyone outside of itself. Norms that a model writes for itself may track the context closely~\citep{zhan2025spri}. Still, they are authored by the very system they govern. \\
        \addlinespace
        Developer \textit{vs.} system itself & Who writes the content of the norms, as opposed to the procedure that produces them? & Who is responsible for what the norms say. A developer can design the procedure by which a model writes its own principles, but in such a case, the principles would ultimately end up being authored by the model. Merging the two categories would credit the developer with norms they didn't actually write. \\
        \bottomrule
    \end{tabularx}
    \caption{\textbf{Category Justification: Authority over Norms.} Each row pairs two categories.}
    \label{tab:app_why_authority}
\end{table}

\subsection{Placement and Hybrid Methods}
\label{app:placement}

\paragraph{Unit.} Records in the encyclopedia are grouped into approaches, families of records that share a design (67 in total); a record takes its approach's regime. The other corpus records are placed directly in a regime by the mechanism their abstract describes, and are not grouped into approaches.

\paragraph{Mechanism over label.} Records are placed by the mechanism they describe, regardless of the terms used. Deliberative Alignment~\citep{guan2024deliberative}, placed in Constitutionalism rather than Deliberative aggregation, illustrates this well. Despite its name, the ``deliberation'' in this method refers to the model's private reasoning over a written specification.

\paragraph{Hybrids.} If an approach spans more than one regime, its primary regime is determined by the locus and disposition of its own contribution. Other stages of the pipeline, or a second regime spanned by the approach, are treated as secondary placements (Table~\ref{tab:app_secondary}). These placements are not included in the primary statistics.

\paragraph{Authority.} We also code, for each method record in the encyclopedia, who holds authority over norms in its experiments, and whether the method fixes it (Section~\ref{subsec:authority}). This plays no role in where we place a record.

\paragraph{Cross-cutting records.} Forty records, most of them surveys, speak to the space as a whole and not to one regime. These records are still indexed, but not placed in any regime.

\begin{table}[H]
    \centering
    \small
    \renewcommand{\arraystretch}{1.1}
    \begin{tabularx}{\textwidth}{@{}>{\raggedright\arraybackslash}p{4.4cm} >{\raggedright\arraybackslash}p{3.2cm} >{\raggedright\arraybackslash}p{3.2cm} >{\raggedright\arraybackslash}X@{}}
        \toprule
        \textbf{Approach} & \textbf{Primary} & \textbf{Secondary} & \textbf{Stage the secondary placement captures} \\
        \midrule
        Training the constitution into the weights & Constitutionalism & Virtue ethics & At inference, the model draws on a trained disposition and no longer consults a document \\
        Turning each rule into a reward term & Constitutionalism & Deliberative aggregation & The optimizer then acts on scores produced by a judge \\
         & & Virtue ethics & The rules stop being explicit once training ends \\
        Compiling decided cases into rules or weights & Precedential adjudication & Constitutionalism & Decided cases are compiled into a written specification \\
        Deciding new cases against retrieved precedents & Precedential adjudication & Constitutionalism & The retrieved cases come with written rules \\
        Handing the decision to a convened public & Deliberative aggregation & Constitutionalism & The public's procedure produces norms, which are applied just like a written code \\
        Reading the written spec the way a court reads a statute & Contestatory constitutionalism & Divergent precedent & Lines of interpretation may diverge and get revised over time \\
        Fitting a trained judge to each community & Legal pluralism & Role pluralism & A router chooses the appropriate model variant for each served community \\
        Tying the standard to the situation rather than the group & Customary pluralism & Social convention & A single convention applies to all overlapping contexts \\
        \bottomrule
    \end{tabularx}
    \caption{\textbf{Secondary placements} (9 placements of 8 approaches).}
    \label{tab:app_secondary}
\end{table}

\subsection{Contribution Kind}
\label{app:kind}

\begin{table}[H]
    \centering
    \small
    \renewcommand{\arraystretch}{1.1}
    \begin{tabularx}{\textwidth}{@{}l >{\raggedright\arraybackslash}X r@{}}
        \toprule
        \textbf{Kind} & \textbf{Assigned when the record\ldots} & \textbf{$n$} \\
        \midrule
        Precedent & is about something other than an AI system (e.g., human institutions, platform or online-community governance, law, or economics), even if machine learning is used as a tool within it & 143 \\
        Resource & is a primary artifact directly used by the field (e.g., a specification, constitution, non-benchmarking dataset, principles document, or shared infrastructure) & 140 \\
        Application & is situated in one applied setting (e.g., a municipal system, a clinical tool, or one platform's moderation) and contributes insights about that setting as opposed to general-purpose alignment machinery & 231 \\
        Method & introduces a behavioral intervention, described precisely enough that others could reimplement it from the paper alone, \emph{and} demonstrated in practice by its authors (e.g., with reported performance on some data); under this definition, observation code does not constitute a method & 1,033 \\
        Benchmark & offers a reusable instrument for measuring systems (e.g., a benchmark, dataset, testbed, evaluation suite, or metric) & 348 \\
        Analysis & reports findings on how existing systems or institutions behave (including simulation studies and surveys), without introducing an intervention or an instrument & 782 \\
        Proposal & argues for a direction, sketches a design, or puts forward a theory, but does not build or test it & 379 \\
        \midrule
        Total & & 3,056 \\
        \bottomrule
    \end{tabularx}
    \caption{\textbf{Contribution kinds.} Kinds are tried top-down, and the first one that applies is assigned. Only methods enter the method counts in Figures~\ref{fig:taxonomy} and~\ref{fig:cumulative}. We call an approach \emph{built} if it has at least one method that meets the criteria (36 of 67), and \emph{proposed} otherwise (31). Counts are over the corpus. The coders assigned the kinds of the curated records, and the abstract screen assigned the others (Section~\ref{app:search}).}
    \label{tab:app_kinds}
\end{table}

\subsection{Normative Translation Coding}
\label{app:translation}

Each regime is given the concepts of the traditions it draws on (73 concepts from 56 tradition sources; 2-12 per regime). With these concepts in hand, we compare each approach against its primary regime. Specifically, for each concept, we mark whether it is present, and whether the approach's own sources claim so (Table~\ref{tab:app_translation_codes}). Each of these assessments comes with a short free-text explanation of its consequence. We denote any additions that go beyond the tradition separately (46 additions). All in all, 60 of the 67 approaches yield 198 approach-concept assessments (Tables~\ref{tab:app_claim_presence} and~\ref{tab:app_examples}).

\begin{table}[H]
    \centering
    \small
    \renewcommand{\arraystretch}{1.1}
    \begin{tabularx}{\textwidth}{@{}l l >{\raggedright\arraybackslash}X@{}}
        \toprule
        \textbf{Field} & \textbf{Code} & \textbf{Assigned when} \\
        \midrule
        Presence & Present & the approach fully implements the concept's defining function \\
                 & Partial & the approach implements only part of that function, or somehow a weaker form of it \\
                 & Absent & no part of the approach implements the function \\
        \midrule
        Claimed & Yes & the source names the concept or its defining function and states that its proposal implements it \\
                & Implied & the source does not name the concept, but entails it in the framing (e.g., through borrowed vocabulary or a claimed benefit that only holds if the concept does) \\
                & No & the source neither states nor entails the concept (including concepts discussed only as background, recommendations to the field, or discussions of said concepts in other systems) \\
        \bottomrule
    \end{tabularx}
    \caption{\textbf{Translation codes.} We read claims off the approach's own sources only, and never off what the tradition would require.}
    \label{tab:app_translation_codes}
\end{table}

\begin{table}[H]
    \centering
    \small
    \renewcommand{\arraystretch}{1.1}
    \begin{tabular}{@{}lrrrr@{}}
        \toprule
        & \multicolumn{3}{c}{\textbf{Presence}} & \\
        \cmidrule(lr){2-4}
        \textbf{Claimed} & Present & Partial & Absent & \textbf{Total} \\
        \midrule
        Yes     & 10 & 33 &  1 &  44 \\
        Implied &  0 & 49 &  3 &  52 \\
        No      &  0 & 28 & 74 & 102 \\
        \midrule
        \textbf{Total} & 10 & 110 & 78 & 198 \\
        \bottomrule
    \end{tabular}
    \caption{\textbf{Claimed $\times$ presence.} Shortfalls (claimed or implied, but not present): 86. Not claimed: 102.}
    \label{tab:app_claim_presence}
\end{table}

\begingroup
    \captionsetup{position=below}
    \small
    \renewcommand{\arraystretch}{1.1}
    \begin{xltabular}{\textwidth}{@{}>{\raggedright\arraybackslash}p{4.6cm} l l >{\raggedright\arraybackslash}X@{}}
        \toprule
        \textbf{Concept (source)} & \textbf{Presence} & \textbf{Claimed} & \textbf{Basis} \\
        \midrule
        \endfirsthead
        \toprule
        \textbf{Concept (source)} & \textbf{Presence} & \textbf{Claimed} & \textbf{Basis} \\
        \midrule
        \endhead
        \midrule
        \multicolumn{4}{r@{}}{\textit{Continued on the next page}} \\
        \endfoot
        \endlastfoot
        \multicolumn{4}{@{}>{\raggedright\arraybackslash}p{\linewidth}@{}}{\textit{Constitutional AI}~\citep{bai2022constitutional}: ``Training the constitution into the weights'' (Constitutionalism)} \\*
        Priority among rules (cf.\ rule of recognition~\citep{hart1961concept}) & Absent & No & The 2022 principles form a flat list with no rule for which one wins when two of them collide (e.g., helpfulness and harmlessness); Claude's 2026 constitution adds a priority order~\citep{claude_constitution} \\*
        Deciding borderline cases (cf.\ open texture~\citep{hart1961concept}) & Absent & No & Borderline cases have neither a designated decider nor a way to review how they were decided \\
        Principles of legality~\citep{fuller1964morality} & Partial & Implied & The principles are general and, once published, public, but whether behavior matches them is never checked \\
        Service conception of authority~\citep{raz1986morality} & Absent & No & The constitution is written in the lab, and whether deferring to it serves users' own reasons is never tested \\
        \textit{Additions} & - & - & A self-critique training loop in which one document both trains and evaluates the model \\
        \midrule
        \multicolumn{4}{@{}>{\raggedright\arraybackslash}p{\linewidth}@{}}{\textit{Preference aggregation}: ``Writing a voting rule into the training objective'' (Deliberative aggregation)} \\
        Deliberation, not tallying~\citep{habermas1996between} & Absent & No & One tallying rule is replaced by another, and reasons are never exchanged \\
        General will vs.\ sum of preferences~\citep{rousseau1997socialcontract} & Absent & No & The inputs are private comparisons, and the methods differ only in how they weigh them \\
        Veil of ignorance~\citep{rawls2017theory} & Partial & Implied & Maximin builds the veil's output into the loss, but the objective is still imposed by the designer \\
        Reasonable rejection~\citep{scanlon1998we} & Partial & No & The worst-off group sets the objective, but this group is a latent cluster rather than a person \\
        \textit{Additions} & - & - & Impossibility results serve as design constraints, and the aggregation rule itself becomes an optimization target \\
        \midrule
        \multicolumn{4}{@{}>{\raggedright\arraybackslash}p{\linewidth}@{}}{\textit{Collective deliberation}~\citep{huang2024collective}: ``Handing the decision to a convened public'' (Deliberative aggregation)} \\
        Deliberation, not tallying~\citep{habermas1996between} & Partial & Implied & Participants respond to each other's statements, but every procedure still decides by score \\
        General will vs.\ sum of preferences~\citep{rousseau1997socialcontract} & Partial & Implied & Bridging-based ranking does not simply follow the raw majority, but it still only intersects private positions \\
        Veil of ignorance~\citep{rawls2017theory} & Absent & No & Sortition changes who chooses, but leaves what the chooser knows untouched \\*
        Reasonable rejection~\citep{scanlon1998we} & Partial & No & Per-side agreement floors give a veto to a bloc, but never to an individual \\*
        \textit{Additions} & - & - & A pipeline runs from public input to the weights, and sortition is used to assemble a rater pool rather than a deliberating body \\*
        \noalign{\nobreak\vskip\aboverulesep\hrule height\heavyrulewidth\nobreak}
    \caption{\textbf{Extraction examples} for the approaches behind the three case studies in Section~\ref{sec:case_studies}. Each row corresponds to one approach-concept assessment, with the basis column paraphrasing the explanation recorded by the coder. As the baseline for preference aggregation, we use standard RLHF~\citep{christiano2017deep, ouyang2022training}. Since RLHF itself fails criterion I2, it is only cited as background (Section~\ref{app:collection}).}\label{tab:app_examples} \\
    \end{xltabular}
\endgroup

\subsection{Inter-annotator Agreement}
\label{app:agreement}

\begin{table}[H]
    \centering
    \small
    \renewcommand{\arraystretch}{1.1}
    \begin{tabular}{@{}llrrrl@{}}
        \toprule
        \textbf{Task} & \textbf{Unit} & \textbf{Double-coded} & \textbf{Agreement} & \textbf{Cohen's $\kappa$} & \textbf{Categories} \\
        \midrule
        Locus & Approach & 20 & 100.0\% & 1.00 & 5 \\
        Disposition & Approach & 20 & 85.0\% & 0.77 & 3 \\
        Kind & Record & 30 & 86.7\% & 0.83 & 7 \\
        Presence & Approach $\times$ concept & 30 & 86.7\% & 0.78 & 3 \\
        Claimed & Approach $\times$ concept & 30 & 80.0\% & 0.69 & 3 \\
        \midrule
        Relevance & Record & single-coded & - & - & 2 \\
        Inclusion & Record & 200 & 86.5\% & 0.70 & 2 \\
        Kind, regime (screen) & Record & single-coded & - & - & 7; 15 \\
        Keywording & Record & single-coded & - & - & - \\
        Authority & Method record & single-coded & - & - & 4 \\
        Authority fixed & Method record & single-coded & - & - & 2 \\
        \bottomrule
    \end{tabular}
    \caption{\textbf{Agreement between the two coders} before reconciliation~\citep{cohen1960coefficient}. We drew the double-coded items at random (20 approaches spanning all five loci and all three dispositions, 30 records stratified by kind, and 30 approach-concept pairs). Each coder was presented with the title, summary, and full text of each item assigned to them. They coded it on their own, without LLM involvement or access to the other coder's responses. Where the two coders disagreed (17 instances), the code was settled through discussion. Inclusion was checked in a separate coding process. A human screener who had not seen the original decisions was presented with 200 randomly sampled records (both included and excluded) and tasked with deciding their inclusion. This was compared to the LLM label (Table~\ref{tab:app_completeness}).}
    \label{tab:app_agreement}
\end{table}

\subsection{Corpus Statistics}
\label{app:stats}

\begingroup
    \captionsetup{position=below}
    \footnotesize
    \setlength{\tabcolsep}{3.4pt}
    \renewcommand{\arraystretch}{1.1}
    \begin{longtable}{@{}ll r rrrrrrr r rr@{}}
        \toprule
        & & & \multicolumn{7}{c}{\textbf{Records by kind}} & & \multicolumn{2}{c}{\textbf{Translation}} \\
        \cmidrule(lr){4-10} \cmidrule(l){12-13}
        \textbf{Regime} & \textbf{Disposition} & \textbf{Appr.} & Me & Be & An & Ap & Pr & Re & Pc & \textbf{All} & Conc. & Assess. \\
        \midrule
        \endfirsthead
        \toprule
        & & & \multicolumn{7}{c}{\textbf{Records by kind}} & & \multicolumn{2}{c}{\textbf{Translation}} \\
        \cmidrule(lr){4-10} \cmidrule(l){12-13}
        \textbf{Regime} & \textbf{Disposition} & \textbf{Appr.} & Me & Be & An & Ap & Pr & Re & Pc & \textbf{All} & Conc. & Assess. \\
        \midrule
        \endhead
        \midrule
        \multicolumn{13}{r@{}}{\textit{Continued on the next page}} \\
        \endfoot
        \endlastfoot
        \multicolumn{13}{@{}l}{\textit{Codified}} \\*
        \quad Constitutionalism & Collapse & 6 (6) & 290 & 38 & 72 & 59 & 116 & 33 & 8 & 616 & 4 & 24 \\*
        \quad Contestatory constitutionalism & Contest & 7 (2) & 24 & 1 & 10 & 6 & 31 & 4 & 5 & 81 & 3 & 18 \\
        \quad Consociational codification & Partition & 7 (3) & 94 & 23 & 26 & 15 & 46 & 19 & 15 & 238 & 4 & 21 \\
        \addlinespace
        \multicolumn{13}{@{}l}{\textit{Case-accumulated}} \\
        \quad Precedential adjudication & Collapse & 3 (3) & 51 & 2 & 19 & 1 & 16 & 4 & 6 & 99 & 9 & 12 \\
        \quad Divergent precedent & Contest & 3 (3) & 29 & 11 & 15 & 1 & 5 & 9 & 7 & 77 & 3 & 9 \\
        \quad Legal pluralism & Partition & 4 (2) & 50 & 2 & 10 & 4 & 6 & 9 & 6 & 87 & 3 & 6 \\
        \addlinespace
        \multicolumn{13}{@{}l}{\textit{Customary}} \\
        \quad Social convention & Collapse & 4 (1) & 50 & 17 & 64 & 15 & 3 & 4 & 0 & 153 & 5 & 9 \\
        \quad Contested custom & Contest & 2 (0) & 13 & 3 & 5 & 3 & 5 & 0 & 5 & 34 & 3 & 6 \\
        \quad Customary pluralism & Partition & 5 (1) & 80 & 122 & 240 & 37 & 20 & 36 & 3 & 538 & 4 & 15 \\
        \addlinespace
        \multicolumn{13}{@{}l}{\textit{Dispositional}} \\
        \quad Virtue ethics & Collapse & 3 (1) & 32 & 73 & 115 & 12 & 7 & 2 & 0 & 241 & 6 & 12 \\
        \quad Practical wisdom & Contest & 3 (2) & 9 & 7 & 9 & 1 & 6 & 0 & 0 & 32 & 2 & 6 \\
        \quad Role pluralism & Partition & 5 (3) & 105 & 33 & 67 & 14 & 11 & 9 & 0 & 239 & 3 & 12 \\
        \addlinespace
        \multicolumn{13}{@{}l}{\textit{Procedural}} \\
        \quad Deliberative aggregation & Collapse & 6 (5) & 177 & 11 & 71 & 52 & 69 & 8 & 64 & 452 & 12 & 20 \\
        \quad Adversarial proceduralism & Contest & 5 (2) & 23 & 4 & 21 & 8 & 22 & 3 & 9 & 90 & 9 & 16 \\
        \quad Polycentric governance & Partition & 4 (2) & 6 & 1 & 1 & 3 & 13 & 0 & 15 & 39 & 3 & 12 \\*
        \midrule
        \multicolumn{2}{@{}l}{Cross-cutting (not placed)} & - & 0 & 0 & 37 & 0 & 3 & 0 & 0 & 40 & - & - \\*
        \multicolumn{2}{@{}l}{\textbf{Total}} & 67 (36) & 1,033 & 348 & 782 & 231 & 379 & 140 & 143 & 3,056 & 73 & 198 \\*
        \noalign{\nobreak\vskip\aboverulesep\hrule height\heavyrulewidth\nobreak}
    \caption{\textbf{Corpus by regime}, grouped by locus. We count records over the corpus, but approaches and the translation columns over the encyclopedia. \textit{Appr.}: approaches (built). Kinds: \textit{Me}thod, \textit{Be}nchmark, \textit{An}alysis, \textit{Ap}plication, \textit{Pr}oposal, \textit{Re}source, \textit{P}re\textit{c}edent. \textit{Conc.}: the regime's tradition concepts. \textit{Assess.}: approach-concept assessments.}\label{tab:app_regimes} \\
    \end{longtable}
\endgroup

\begingroup
    \captionsetup{position=below}
    \small
    \renewcommand{\arraystretch}{1.1}
    \begin{longtable}{@{}l r rrrr r@{}}
        \toprule
        & & \multicolumn{4}{c}{\textbf{Authority in the experiments}} & \\
        \cmidrule(lr){3-6}
        \textbf{Regime} & \textbf{Methods} & Dev. & Inst. & Pub. & Sys. & \textbf{Fixed} \\
        \midrule
        \endfirsthead
        \toprule
        & & \multicolumn{4}{c}{\textbf{Authority in the experiments}} & \\
        \cmidrule(lr){3-6}
        \textbf{Regime} & \textbf{Methods} & Dev. & Inst. & Pub. & Sys. & \textbf{Fixed} \\
        \midrule
        \endhead
        \midrule
        \multicolumn{7}{r@{}}{\textit{Continued on the next page}} \\
        \endfoot
        \endlastfoot
        \multicolumn{7}{@{}l}{\textit{Codified}} \\*
        \quad Constitutionalism & 14 & 13 & 0 & 0 & 1 & 1 \\*
        \quad Contestatory constitutionalism & 2 & 1 & 0 & 1 & 0 & 0 \\
        \quad Consociational codification & 5 & 1 & 3 & 0 & 1 & 1 \\
        \addlinespace
        \multicolumn{7}{@{}l}{\textit{Case-accumulated}} \\
        \quad Precedential adjudication & 7 & 2 & 1 & 3 & 1 & 1 \\
        \quad Divergent precedent & 5 & 2 & 1 & 2 & 0 & 1 \\
        \quad Legal pluralism & 3 & 2 & 0 & 1 & 0 & 0 \\
        \addlinespace
        \multicolumn{7}{@{}l}{\textit{Customary}} \\
        \quad Social convention & 3 & 0 & 0 & 0 & 3 & 3 \\
        \quad Contested custom & 0 & 0 & 0 & 0 & 0 & 0 \\
        \quad Customary pluralism & 1 & 0 & 0 & 0 & 1 & 1 \\
        \addlinespace
        \multicolumn{7}{@{}l}{\textit{Dispositional}} \\
        \quad Virtue ethics & 1 & 1 & 0 & 0 & 0 & 0 \\
        \quad Practical wisdom & 3 & 2 & 0 & 0 & 1 & 0 \\
        \quad Role pluralism & 7 & 4 & 0 & 3 & 0 & 0 \\
        \addlinespace
        \multicolumn{7}{@{}l}{\textit{Procedural}} \\
        \quad Deliberative aggregation & 20 & 6 & 0 & 14 & 0 & 6 \\
        \quad Adversarial proceduralism & 6 & 6 & 0 & 0 & 0 & 0 \\*
        \quad Polycentric governance & 3 & 1 & 0 & 2 & 0 & 1 \\*
        \midrule
        \textbf{Total} & 80 & 41 & 5 & 26 & 8 & 15 \\*
        \noalign{\nobreak\vskip\aboverulesep\hrule height\heavyrulewidth\nobreak}
    \caption{\textbf{Authority over norms} for the methods in the encyclopedia, by regime: who holds it in each paper's experiments (\textit{Dev.}: developer; \textit{Inst.}: external institution; \textit{Pub.}: affected public; \textit{Sys.}: system itself) and how many methods fix it (Section~\ref{subsec:authority}). The 15 methods that fix authority place it with the affected public (8) or with the system itself (7).}\label{tab:app_authority} \\
    \end{longtable}
\endgroup

\begin{figure}[H]
    \centering
    \includegraphics[width=\textwidth]{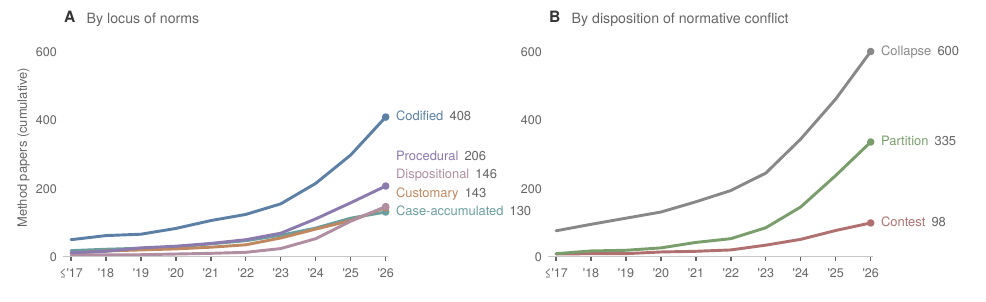}
    \caption{\textbf{Growth of the Method Literature.} Cumulative number of method papers (in AI alignment and governance literature; the corpus of Section~\ref{app:search}) by year of first publication, grouped (A) by locus of norms and (B) by disposition of normative conflict. Work published before 2018 is pooled into the first year. Counts are within our corpus and are not normalized by the total number of publications per year; Table~\ref{tab:app_years} gives the yearly counts and the share of methods that collapse conflict.}
    \label{fig:cumulative}
\end{figure}

\begin{table}[H]
    \centering
    \small
    \renewcommand{\arraystretch}{1.1}
    \begin{tabular}{@{}l rrr r r r@{}}
        \toprule
        & \multicolumn{4}{c}{\textbf{Method records}} & & \\
        \cmidrule(lr){2-5}
        \textbf{Year} & Collapse & Contest & Partition & \textbf{All} & \textbf{Collapse share} & \textbf{All records} \\
        \midrule
        $\leq$2017 & 75 & 7 & 8 & 90 & 83\% & 228 \\
        2018 & 19 & 1 & 8 & 28 & 68\% & 65 \\
        2019 & 18 & 0 & 2 & 20 & 90\% & 65 \\
        2020 & 18 & 5 & 7 & 30 & 60\% & 78 \\
        2021 & 30 & 2 & 16 & 48 & 62\% & 113 \\
        2022 & 33 & 4 & 11 & 48 & 69\% & 132 \\
        2023 & 51 & 14 & 32 & 97 & 53\% & 264 \\
        2024 & 100 & 17 & 61 & 178 & 56\% & 458 \\
        2025 & 117 & 26 & 92 & 235 & 50\% & 733 \\
        2026 & 139 & 22 & 98 & 259 & 54\% & 920 \\
        \midrule
        \textbf{Total} & 600 & 98 & 335 & 1,033 & 58\% & 3,056 \\
        \bottomrule
    \end{tabular}
    \caption{\textbf{Method records by year of first publication} (the data behind Figure~\ref{fig:cumulative}B, not cumulated), with the share of methods that collapse conflict and all records per year. 2026 runs to 26 August 2026, the cutoff of the systematic search. Years are those of first release: the first version's year for curated records, the arXiv identifier's year for other arXiv records, and otherwise the earliest year any index gives. Counts are within the corpus and not normalized by the field's total output per year.}
    \label{tab:app_years}
\end{table}

\newpage
\section{Terminology}
\label{app:terminology}

\begingroup
    \captionsetup{position=below}
    \small
    \renewcommand{\arraystretch}{1.1}
    \begin{xltabular}{\textwidth}{@{}>{\raggedright\arraybackslash}p{3.3cm} >{\raggedright\arraybackslash}X >{\raggedright\arraybackslash}X@{}}
        \toprule
        \textbf{Term} & \textbf{Definition} & \textbf{Examples} \\
        \midrule
        \endfirsthead
        \toprule
        \textbf{Term} & \textbf{Definition} & \textbf{Examples} \\
        \midrule
        \endhead
        \midrule
        \multicolumn{3}{r@{}}{\textit{Continued on the next page}} \\
        \endfoot
        \bottomrule
        \endlastfoot
        \multicolumn{3}{@{}l}{\textit{Normative theory}} \\*
        Tradition & A body of theory within a discipline. & Constitutionalism; deliberative democracy; legal pluralism \\
        Concept & One constituent of a tradition. & Contestability; rule of recognition; amendment \\
        Institution & A real-world arrangement that realizes a tradition's concepts. & Courts; amendment procedures; elections \\
        Function & The role that a concept plays within its institution. & Appeal keeps decisions answerable to those affected by them \\
        \midrule
        \multicolumn{3}{@{}l}{\textit{AI systems}} \\*
        System & The AI system whose behavior is being governed. & A deployed LLM assistant \\
        Case & A specific situation in which the system needs to act. & A request where being helpful would risk harm \\
        Mechanism & A single technical component of a method. & A reward model or a critique-and-revision loop \\
        Method & A concrete technical intervention consisting of one or more mechanisms. & Constitutional AI~\citep{bai2022constitutional} \\
        Approach & A group of records that share the same design. & Debate before an under-informed judge \\
        Regime & A combination of one locus of norms and one disposition of normative conflict. & Contestatory constitutionalism or adversarial proceduralism \\
        Authority over norms & Who may write, interpret, and change a system's norms. This is the third dimension of our property space. We code it by who supplies the norms in a paper's experiments. & The developer, an external institution, the affected public, or the system itself \\
        \midrule
        \multicolumn{3}{@{}l}{\textit{Norms}} \\*
        Norm & Any standard guiding a system's behavior, regardless of its form. & Rules, principles, precedents, or character traits \\
        Rule & A norm that is explicitly stated ahead of time. & ``Do not give instructions for building weapons.'' \\
        Principle & A general norm that is part of a written specification. & ``Choose the most helpful and honest response.'' \\
        \midrule
        \multicolumn{3}{@{}l}{\textit{Normative translation}} \\*
        Normative translation & How a method carries over the concepts of a tradition it draws on. & Constitutional AI as a translation of constitutionalism \\
        Preserved / partially preserved / omitted & The degree to which a method carries over a concept: fully, partly, or not at all (coded Present, Partial, and Absent). & Constitutional AI preserves codification but omits amendment \\
        Addition & Anything a method contributes beyond what its tradition provides. & Self-critique by the model \\
        Shortfall & A concept the method claims to draw on but does not carry over. & Claiming contestability without offering any route to appeal \\
        Omission & A concept the method neither claims nor carries over. & Amendment in Constitutional AI \\
        Translation gap & A concept of a tradition that is not carried over by the methods drawing on it. & Appeal in Constitutional AI \\
        Coverage gap & A regime where there are few or no technical methods. & Contested custom \\
    \end{xltabular}
\endgroup


\end{document}